\documentclass[aps,prl,superscriptaddress,twocolumn,longbibliography]{revtex4-1}
\usepackage[utf8]{inputenc}
\usepackage{tikz-cd}
\usepackage{color}
\usepackage{dsfont}
\usepackage{bm}
\usepackage{mathtools}
\usepackage{amsthm}
\usepackage{amsfonts,amssymb,amsmath}
\usepackage[hidelinks]{hyperref}
\usepackage{physics} \usepackage{multirow}
\usepackage{graphicx}

\usepackage[export]{adjustbox}
\usepackage{verbatim}
\usepackage[normalem]{ulem}

\newcommand{\CL}[1]{\textsf{ \color{blue!95!black} (CL: #1)}}

\begin{document}

%\title{Phase transition in the projected ensemble from random permutation quantum dynamics}
\title{Metrological Characterization of Strong-to-Weak Spontaneous Symmetry Breaking %Diagnosing Local Strong-to-Weak Spontaneous Symmetry Breaking via the  Quantum Fisher Information Loss 
%\textcolor{red}{WW: I like the first!}
}

\author{Chang Liu}
\altaffiliation{\href{mailto:changliu@nus.edu.sg}{changliu@nus.edu.sg}}
\affiliation{Department of Physics, National University of Singapore, Singapore 117551}
\affiliation{Centre for Quantum Technologies, National University of Singapore,   Singapore 117543}

\author{Wen Wei Ho}
\altaffiliation{\href{mailto:wenweiho@nus.edu.sg}{wenweiho@nus.edu.sg}}
\affiliation{Department of Physics, National University of Singapore, Singapore 117551}
\affiliation{Centre for Quantum Technologies, National University of Singapore,   Singapore 117543}

\begin{abstract} 

 We establish a faithful diagnostic of %local
%\textcolor{red}{if you have two-sided bounds on both local and global why only say local here?}
strong-to-weak spontaneous symmetry breaking (SWSSB) through the lens of quantum parameter estimation. For a parameter encoded in a strongly symmetric state via a local charged rotation, we consider the quantum Fisher information (QFI) loss defined as the normalized reduction in QFI when part of the system is inaccessible.
%the quantum Fisher information (QFI) loss is defined as the normalized\CL{rescaled?} reduction in QFI when part of the system is inaccessible. 
%\textcolor{red}{consider: For a parameter ..., we consider the QFI loss defined as an appropriately normalized reduction in QFI when part of the system is inaccessible.}
We show that erasing the exterior of a finite region surrounding the rotated site yields a QFI loss bounded from above and below by the local fidelity correlator, thereby diagnosing local SWSSB in the absence of conventional symmetry breaking. This correspondence is verified analytically and numerically in various examples including Gaussian fermions, thermal eigenstates, and decohered spin systems.
In particular, we prove under the eigenstate thermalization hypothesis (ETH) that energy eigenstates of nonintegrable Hamiltonians have nonvanishing QFI loss, and hence local SWSSB. 
We further show that under single-site erasure, the QFI loss  satisfies analogous two-sided bounds with the two-point fidelity correlator, thus likewise serving as a diagnostic of global SWSSB at long distances. %This framework applies to any compact on-site symmetry group, both Abelian and non-Abelian. 
Moreover, our framework applies to any compact on-site symmetry group, including non-Abelian groups.
% wherein the QFI loss is isotropic within each irreducible multiplet of charged operators.
% , without requiring basis optimization.\CL{do we need to mention that?}
Our results reveal an operational meaning of local and global SWSSB tied to quantum metrology: SWSSB precludes attaining the optimal global precision under restricted access, linking mixed-state phases of matter to fundamental sensitivity limits.
%---------------------------------------
%In mixed states, the distinction between strong and weak symmetry extends this framework to strong-to-weak spontaneous symmetry breaking, commonly characterized by nonlinear fidelity correlators. In this work, we propose quantum Fisher information loss under remote erasure as an operational diagnostic of this order. We encode a parameter through a local symmetry-changing rotation and quantify the reduction in optimal sensitivity when a distant region becomes inaccessible. For states in a scalar strong-symmetry sector, we prove that a persistent loss upon erasing the distant exterior is equivalent to local fidelity order. This establishes a direct physical consequence of local strong-to-weak symmetry breaking: no finite observation region can recover the full sensitivity to a locally encoded parameter. Under translation invariance and the existence of the relevant thermodynamic and long-distance limits, we further prove that erasing a single distant site diagnoses global fidelity order. We illustrate these results using Gaussian states, symmetry-projected Gibbs states, thermal eigenstates, and the decohered Ising model, showing that states with identical local thermal properties can exhibit different responses to single-site erasure. Finally, we identify a product measurement attaining the retained quantum Fisher information in the Ising model, connecting mixed-state symmetry breaking to the spatial requirements of optimal parameter estimation.
\end{abstract}
\date{\today}
\maketitle

\newpage

{\it Introduction.}---Symmetry plays a central role in physics. One of its most celebrated manifestations, spontaneous symmetry breaking, provides a unifying framework for understanding phases of matter: in Landau's paradigm, phases are distinguished by their patterns of symmetry breaking~\cite{landau2013statistical}. % , which are diagnosed by long-range correlations of local order parameters~
%In open quantum systems, however, 
Recent work has uncovered refinements to this picture in open quantum systems:  a mixed state can be symmetric in two distinct ways~\cite{buvca2012note, albert2014symmetries, albert2018lindbladians,  de2022symmetry, ma2023average, lieu2020symmetry}. %for a symmetry $U$, 
Under a group of symmetry transformations, 
a density matrix $\rho$ has a \emph{strong} symmetry if every pure state underlying it carries the same symmetry charge, while it has a \emph{weak} symmetry if it is invariant only on average (thus allowing for an incoherent mixture of different charges). 
% a density matrix $\rho$ has a \emph{strong} symmetry if $U\rho=e^{i\phi}\rho$, so that every pure-state component of $\rho$ carries the same symmetry charge, and a \emph{weak} symmetry if $U\rho U^\dagger=\rho$, allowing an incoherent mixture of different charges. 
This distinction allows for a novel symmetry-breaking pattern 
called strong-to-weak spontaneous symmetry breaking (SWSSB) wherein the strong symmetry is spontaneously broken down to a weak symmetry which remains unbroken; this has no pure-state counterpart and underpins new phases intrinsic to mixed states~\cite{lee2023quantum,ma2025topological,lessa2025strong,sala2024spontaneous,
zhang2025strong,ogunnaike2023unifying,moudgalya2024symmetries,gu2025spontaneous,
huang2025hydrodynamics,hauser2026strong,kim2024error,kuno2024strong,
chen2025strong,liu2025diagnosing,weinstein2025efficient,feng2025pseudo,
kuno2025intrinsic,guo2025quantum,ziereis2025strong,lu2025holographic,
kusuki2026resource,
wang2026strong,lee2026charge,zhang2024fluctuation,sun2025scheme,
guo2025strong,orito2025strong,shah2025instability,moharramipour2024symmetry,
shu2026universal,ding2026strong,sala2026climbing}.

 % SWSSB has emerged as an organizing principle for mixed-state phases, with connections to decoherence-induced phase transitions, quantum error correction, and the hydrodynamics of conserved quantities.

Unlike conventional symmetry breaking, SWSSB is not revealed by ordinary correlation functions, which are linear in the density matrix. It is diagnosed instead by nonlinear information-theoretic quantities, such as the Uhlmann fidelity correlator $F(\rho,O_iO_j^\dagger\rho\,O_jO_i^\dagger)$~\cite{lessa2025strong}, where $O_i$ is a suitable local charged operator and $F(\rho,\sigma):=\mathrm{Tr}\sqrt{\sqrt{\rho}\,\sigma\sqrt{\rho}}$. In the absence of ordinary charged long-range order, the system exhibits SWSSB when the fidelity correlator remains nonzero as $|i-j|\to\infty$. Physically, this means that moving a charge between distant points does not make the state perfectly distinguishable from the original one. Later work proved that the R\'enyi-1 (Wightman) correlator $\mathrm{Tr}(\sqrt{\rho}\,O_iO_j^\dagger\sqrt{\rho}\,O_jO_i^\dagger)$ is an equivalent order parameter~\cite{liu2025diagnosing, weinstein2025efficient}. 
%However, all these quantities are nonlinear observables of the global density matrix, which 
The nonlinear nature of these observables 
makes SWSSB difficult to diagnose efficiently in large systems~\cite{feng2025pseudo}. 
% Indeed, without knowledge of the state, it was shown that SWSSB cannot be detected with resources polynomial in the system size~\cite{feng2025pseudo}.

%However, all these quantities are nonlinear observables of the global density matrix, making it a obstacle to efficiently diagonized in a large size system.  without any prior of knowledge, recent work point that polynomial resource with system size cannot detect SWSSB order.

%so that SWSSB cannot generally be diagnosed efficiently in large systems~\cite{}.

%so that SWSSB cannot in general be reliably detected with resources polynomial in the system size

\begin{figure}[t]
\includegraphics[width=0.48\textwidth]{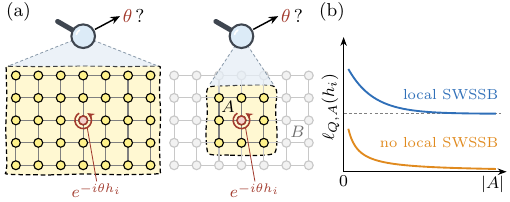}
\caption{
% \textcolor{red}{Main idea: QFI loss under exterior erasure is equivalent to SWSSB. }\CL{equivalent to local SWSSB?}
Diagnosing SWSSB via QFI erasure loss.
  (a)~A parameter $\theta$ is encoded in a strongly symmetric state $\rho$ by
  the local unitary $e^{-i\theta h_i}$ at site $i$, and estimated either by a
  global measurement on the whole system (left) or by a   measurement
  restricted to subsystem $A$, with its complement erased (right). 
  The attainable precisions are limited by the respective QFIs, whose 
  difference defines the QFI loss $\ell_{Q,A}(h_i)$.
  %The precision is limited by the QFIs, respectively, whose difference defines the exterior QFI loss $\ell_{Q,A}(h_i)$.
  %A parameter $\theta$ is encoded in a strongly symmetric state $\rho$ by the local unitary $e^{-i\theta h_i}$ at site $i$. Left: a global measurement on the whole system estimates $\theta$ \suggestion{with a precision limited by the QFI $F_Q(\rho,h_i)$}{}. Right: a subsystem measurement restricted to a region $A$ 
  %(yellow), with its complement $B$ erased (gray), 
  %is limited by $F_Q(\sigma_A,h_i)$. The normalized difference defines the exterior QFI loss $\ell_{Q,A}(h_i)$.
  (b)~Assuming no conventional long-range order in the thermodynamic limit, 
  $\ell_{Q,A}(h_{i})$ decays to zero at large $|A|$  when strong symmetry remains unbroken (orange), whereas a nonzero plateau signals local SWSSB (blue). %, meaning optimal estimation of $\theta$ requires access beyond any finite region.
 Here we illustrate this for $A$ being a  finite region, which diagnoses local SWSSB; an analogous statement holds for global SWSSB involving $A$ being the global system with a single site far from $i$ erased.}
  \label{fig:1}
\end{figure}

%introduce local SWSSB, local fidelity, phase stable under 
To address this obstacle, a local formulation of SWSSB has recently been proposed~\cite{divi2026local,liu2026local,zhang2026local}. Local SWSSB is diagnosed by the one-point local fidelity correlator $f_A(O_i)=F(\sigma_A,O_i\sigma_AO_i^\dagger)$, where $\sigma_A$ is the reduced state of a finite region $A$ containing site $i$. Local SWSSB occurs when this fidelity remains nonzero as the boundary of $A$ recedes to infinity, with the thermodynamic limit taken first. 
%The cost of measuring $f_A(O_i)$ depends only on the size of $A$ and not on the total system size, which makes it accessible in large systems. 
% Intuitively, local SWSSB means that the global system has a strong symmetry, while its local subsystems have only a weak symmetry. 
Like global SWSSB (probed by the two-point fidelity correlator or Wightman correlator using the global state), local SWSSB is stable under finite-depth strongly symmetric local channels and 
therefore characterizes universal features of symmetry breaking, though the two  probe different aspects:
% \suggestion{ therefore  characterizes a phase of matter}{is therefore a universal property of strongly symmetric mixed-state phases}, 
% but they probe different aspects of the symmetry-breaking:
the former probes global indistinguishability while the latter local; indeed, global SWSSB implies local SWSSB but not vice versa.

In this Letter, we study local and global SWSSB from the perspective of quantum metrology. We ask a simple question: when a parameter is encoded  in a strongly symmetric state by a local charged  rotation, % generated by a Hermitian charged operator, 
and only part of the system is accessible, how well can it be estimated? 
%can the optimal precision still be reached?
According to quantum estimation theory~\cite{helstrom1976quantum,holevo1982probabilistic,braunstein1994statistical,wiseman2009quantum,paris2009quantum}, the optimal precision for sensing  such a rotation is set by the quantum Fisher information (QFI). %, which sets the optimal precision through the quantum Cram\'er--Rao bound.
To quantify the loss of precision, we define the QFI loss as the normalized difference between the QFI of the global state and that of the state retained after part of the system is erased. % Throughout, we consider states without ordinary symmetry breaking. 
We find that, for any compact on-site symmetry group and for states not exhibiting ordinary symmetry breaking, erasing the exterior of a finite region around the rotated site yields a QFI loss bounded from above and below by the local fidelity correlator. Consequently, the QFI loss provides a faithful diagnostic of local SWSSB.
% : the global optimal precision can be approached by measurements on finite regions if and only if the state has no local SWSSB. 
We verify this correspondence analytically and numerically across several examples, including Gaussian fermions, thermal eigenstates, and decohered spin systems. In particular, we prove under the eigenstate thermalization hypothesis (ETH) that energy eigenstates of nonintegrable Hamiltonians have nonvanishing QFI loss, and hence local SWSSB. 
We then show that erasing even a single site can also preclude optimal parameter estimation: now the resulting QFI loss remains nonzero at long distances precisely when a two-point fidelity correlator between the two sites is nonvanishing, thereby diagnosing global SWSSB. Our results provide an operational meaning of SWSSB in quantum metrology, and more generally link mixed-state phases to fundamental sensitivity limits.

{\it Quantum Fisher information erasure loss.}---%
Consider a standard quantum sensing protocol, in which an unknown parameter $\theta$ is encoded through the unitary transformation $\rho\mapsto\rho_\theta=e^{-i\theta H}\rho\,e^{i\theta H}$, where $H$ is a known Hermitian operator. For $M$ independent repetitions of the experiment, the estimation precision is limited by the QFI $F_Q(\rho,H)$ through the quantum Cram\'er--Rao bound~\cite{helstrom1976quantum,holevo1982probabilistic},
$\operatorname{Var}_\theta(\hat\theta)\geq[M F_Q(\rho,H)]^{-1}$, which holds
for any locally unbiased estimator $\hat\theta$. The QFI is the maximum classical Fisher information attainable by any measurement on $\rho_\theta$ at fixed $\theta$. In terms of the eigendecomposition $\rho=\sum_mp_m|m\rangle\langle m|$, it reads
% \CL{H is used for Hamiltonian in the following section?}
%\CL{FQ is to similar to F fidelity, we can use JQ to denote QFI or use f denote fidelity}
\begin{equation}
  F_Q(\rho,H)=2\!\!\sum_{m,n:\,p_m+p_n>0}\!\!\frac{(p_m-p_n)^2}{p_m+p_n}\,|H_{mn}|^2 .
  \label{eq:QFI}
\end{equation}

In the setting of interest, we take the probe state $\rho$ to be strongly symmetric, $U_g\rho=e^{i\phi_g}\rho$, under a compact on-site symmetry group $G$, namely $U_g=\bigotimes_x u_x(g)$ for $g \in G$; we focus on Abelian symmetries here and discuss the non-Abelian case in the End Matter. We take the generator $H=h_i$ to be supported on a single site $i$, with finite operator norm $\|h_i\|_\infty$, and furthermore charged: 
% , in the sense that its symmetry-invariant component vanishes,
%In the setting of interest, we take the probe state $\rho$ to be strongly symmetric, $U_g\rho=e^{i\phi_g}\rho$, where we assume the Abelian symmetry $G$ is compact and acts on-site \CL{Abelian, mention that discussing non-Abelian in the end matter},
%\textcolor{red}{if set-up is general, just say where $ rho$ is symmetric under a compact on-site symmetry-group; and that we focus on Abelian here and discuss non-Abelian in End Matter}
%namely $U_g=\bigotimes_x u_x(g)$ for $g \in G$, and the generator $H=h_i$ to be supported on a single site $i$, with finite operator norm $\|h_i\|_\infty$. We further require $h_i$ to be charged, in the sense that its symmetry-invariant component vanishes,
%We take the probe state $\rho$ to be strongly symmetric, $U_g\rho=e^{i \phi_g}\rho$, under a compact on-site symmetry group $G$, $U_g=\bigotimes_i u_i(g)$, and choose a local generator $H=h_i$ supported on a single site $i$, with  finite operator norm  $\|h_i\|_\infty$. We choose $h_i$ to be charged in the sense that its symmetry-invariant component vanishes,\CL{check this}
\begin{equation}
  \mathcal{T}_G(h_i)\equiv\int_G dg\,u_i(g)h_iu_i(g)^\dagger=0 ,
  \label{eq:strong}
\end{equation}
where $dg$ is the normalized Haar measure on $G$.

We consider restricting readout to a region $A\ni i$ and erasing its complement $B$.
%We then restrict the readout to a region $A$ which contains $i$ and erase its complement $B$. 
Since $h_i$ acts within $A$,
$\mathrm{Tr}_B\,\rho_\theta=e^{-i\theta h_i}\sigma_A\,e^{i\theta h_i}$ with
$\sigma_A=\mathrm{Tr}_B\,\rho$, so the sensitivity attainable on $A$ is set by
$F_Q(\sigma_A,h_i)$. We define the QFI erasure loss
%~\footnote{The decrease of the QFI under a general noise channel was studied in Ref.~\cite{lu2015robust}; here we take the channel to be the partial trace of $B$ and normalize by $1/4$.}
%%%\CL{footnote: this quantity has been defined in 1405.4052, they consider noise channel and understand the loss as the error of measuring SLD after nosie , here we choose 1/4 to normalization}\CL{$\Delta_{Q,A}(\rho,h_i),\ell_{Q,A}(\rho,h_i), \ell_{Q,A}(h_i)$}
% \CL{we can also delete footnote 48 and just cite ref 78}
\begin{equation}
  \ell_{Q,A}(h_i) =\tfrac14\big[F_Q(\rho,h_i)-F_Q(\sigma_A,h_i)\big] ,
  \label{eq:loss}
\end{equation}
which is nonnegative by QFI monotonicity under quantum channels~\cite{lu2015robust}.
%which is nonnegative by the monotonicity of the QFI under quantum channels. % because the QFI cannot increase under a quantum channel.
The question posed above thus becomes whether $\ell_{Q,A}$ vanishes as $B$ recedes from $i$ in the thermodynamic limit.
%The question posed above thus becomes whether $\ell_{Q,A}$ vanishes as $B$ recedes from $i$ in the thermodynamic limit.
A nonzero $\ell_{Q,A}$ means that even the optimal measurement on $A$ misses part of the global sensitivity; this missing sensitivity resides in correlations between $A$ and $B$.

%A nonzero $\ell_{Q,A}$ in the limit of large $A$ means that even the optimal measurement on $A$ misses part of the global sensitivity; this sensitivity
% As the reduced state of $B$ does not depend on $\theta$, the missing sensitivity 
%resides in the correlations between $A$ and $B$. %This missing information is not stored in $B$, whose reduced state does not depend on $\theta$, but in the correlations between $A$ and $B$.

%which is nonnegative because the QFI cannot increase under a quantum channel. A nonzero $\ell_Q$ means that even the optimal measurement on $A$ misses part of the full-state sensitivity. This part information is not stored in $B$, whose reduced state does not depend on $\theta$, but in the correlations between $A$ and $B$. \CL{mention non-linear observable}

For a strongly symmetric state $\rho$, let $P$ project onto its symmetry sector ($\rho=P\rho P$, $PU_g=e^{i\phi_g}P$). Since $U_g$ is on-site, averaging $PU_gh_iU_g^\dagger P=Ph_iP$ over $G$ gives $Ph_iP=P\,\mathcal{T}_G(h_i)P=0$, so $h_i$ maps the support of $\rho$ into its orthogonal complement. Thus $\langle m|h_i|n\rangle=0$ whenever $p_m,p_n>0$, and only pairs with $p_m>0$, $p_n=0$ survive in Eq.~\eqref{eq:QFI}, yielding
%For a strongly symmetric state, the global QFI $F_Q(\rho,h_i)$ takes a universal form. Let $P$ project onto the symmetry sector in which $U_g$ acts as $e^{i\phi_g}$, so that $\rho=P\rho P$ and $PU_g=e^{i\phi_g}P$. Since $U_g$ acts on site, averaging $PU_gh_iU_g^\dagger P=Ph_iP$ over $G$ gives $Ph_iP=P\,\mathcal{T}_G(h_i)P=0$: the generator maps the support of $\rho$ into its orthogonal complement. Hence $\langle m|h_i|n\rangle=0$ whenever $p_m,p_n>0$, and only pairs with $p_m>0$, $p_n=0$ survive in Eq.~\eqref{eq:QFI}, each with weight $p_m$. Extending the sum over $n$ to a complete basis,
\begin{equation}
  F_Q(\rho,h_i)=4\!\!\sum_{p_m>0,\,p_n=0}\!\!p_m|\langle n|h_i|m\rangle|^2
  =4\,\mathrm{Tr}(\rho h_i^2),
  \label{eq:baseline}
\end{equation}
which equals $4\,\mathrm{Var}_\rho(h_i)$ since $\langle h_i\rangle_\rho=0$. A strongly symmetric mixed state thus attains the pure-state QFI value. Moreover, $h_i$ is supported in $A$, so $\mathrm{Tr}(\rho h_i^2)=\mathrm{Tr}(\sigma_A h_i^2)$ and Eq.~\eqref{eq:loss} becomes %Because erasure of $B$ preserves $\mathrm{Tr}(\rho h_i^2)$, we have
\begin{equation}
  \ell_{Q,A}(h_i)=\mathrm{Tr}(\sigma_A h_i^2)-\tfrac14F_Q(\sigma_A,h_i).
  \label{eq:loss_retained}
\end{equation}
Although $\ell_{Q,A}$ is a nonlinear functional of $\sigma_A$ and hence extractable from measurements solely on $A$, a nonzero value means that optimally estimating $\theta$ itself still requires joint measurements on $A$ and $B$.

{\it Exterior erasure and local SWSSB.}---We first study retaining a finite neighborhood $A$ of the encoding site $i$ and erasing its entire exterior $B$.
%We first take the readout region $A$ to be a finite neighborhood of the encoding site $i$ and erase its entire exterior $B$. 
The natural diagnostic of local SWSSB in this geometry is the local fidelity correlator introduced above, $f_A(h_i)=F(\sigma_A,h_i\sigma_Ah_i)=\|\sqrt{\sigma_A}\,h_i\sqrt{\sigma_A}\|_1$. Our central result is that the QFI loss and the local fidelity correlator bound each other: for any finite system,
\begin{equation}
  f_A(h_i)^2\le\ell_{Q,A}(h_i)\le\|h_i\|_\infty\,f_A(h_i).
  \label{eq:bounds}
\end{equation}

To see this, write Eq.~\eqref{eq:loss_retained} in the eigenbasis of the retained state,
$\sigma_A=\sum_as_a|a\rangle\langle a|$. Using Eq.~\eqref{eq:QFI} and
$\mathrm{Tr}(\sigma_Ah_i^2)=\frac12\sum_{a,b}(s_a+s_b)|(h_i)_{ab}|^2$, we
obtain
\begin{equation}
  \ell_{Q,A}(h_i)=\!\!\sum_{s_a+s_b>0}\!\!\frac{2s_as_b}{s_a+s_b}\,|(h_i)_{ab}|^2 .
  \label{eq:harmonic}
\end{equation}
% The QFI loss thus weighs each $|(h_i)_{ab}|^2$ by the harmonic mean of the populations $s_a$ and $s_b$, whereas the fidelity correlator is the trace norm of $\sqrt{\sigma_A}h_i\sqrt{\sigma_A}$, whose matrix elements $(\sqrt{\sigma_A}h_i\sqrt{\sigma_A})_{ab}=\sqrt{s_as_b}\,(h_i)_{ab}$ are weighted by the geometric mean. 
The harmonic--geometric mean inequality, $2s_as_b/(s_a+s_b)\le\sqrt{s_as_b}$, followed by H\"older's inequality, $|\mathrm{Tr}(XY)|\le\|X\|_1\|Y\|_\infty$, then gives the upper bound: % in Eq.~\eqref{eq:bounds}:
%The QFI loss thus weighs each matrix element of $h_i$ by the harmonic mean of the two populations it connects, whereas the fidelity correlator contains the same matrix elements weighted by the geometric mean, since $(\sqrt{\sigma_A}h_i\sqrt{\sigma_A})_{ab}=\sqrt{s_as_b}\,(h_i)_{ab}$. The harmonic--geometric mean inequality, $2s_as_b/(s_a+s_b)\le\sqrt{s_as_b}$, followed by H\"older's inequality, $|\mathrm{Tr}(XY)|\le\|X\|_1\|Y\|_\infty$, then gives the upper bound in Eq.~\eqref{eq:bounds}:
% \CL{maybe we can use one line equation here?}
\begin{equation}
  \begin{split}
  \ell_{Q,A}(h_i)&\le\sum_{a,b}\sqrt{s_as_b}\,|(h_i)_{ab}|^2\\
  &=\mathrm{Tr}\big(\sqrt{\sigma_A}h_i\sqrt{\sigma_A}h_i\big)\le\|h_i\|_\infty f_A(h_i).
  \end{split}
  \label{eq:wightman}
\end{equation}
% The intermediate quantity is the local Wightman (R\'enyi-1) correlator~\cite{divi2026local, zhang2026local}, which therefore also bounds the QFI loss from above. 
For the lower bound, trace-norm duality gives $f_A(h_i)=\mathrm{Tr}(\sqrt{\sigma_A}h_i\sqrt{\sigma_A}V) =\sum_{s_a+s_b>0}\sqrt{s_as_b}\,(h_i)_{ab}V_{ba}$ for an optimal unitary $V$~\cite{watrous2018theory}. Splitting $\sqrt{s_as_b}=[2s_as_b/(s_a+s_b)]^{1/2}[(s_a+s_b)/2]^{1/2}$ and applying the Cauchy--Schwarz inequality, we obtain
\begin{equation*}
  f_A(h_i)^2\le\ell_{Q,A}(h_i)\sum_{a,b}\frac{s_a+s_b}{2}|V_{ba}|^2
  =\ell_{Q,A}(h_i),
  %\nonumber
\end{equation*}
where the last sum equals one by unitarity of $V$ and normalization of $\sigma_A$. 

Together, the bounds establish that for any strongly symmetric state, the QFI loss on a finite region $A$ vanishes if and only if the local fidelity correlator vanishes.
%Taken together, the two bounds establish the equivalence of the QFI loss and the local fidelity correlator in strongly symmetric states, for any finite local region $A$.
%with an arbitrary compact on-site symmetry group $G$
%
% equivalent to the definition using the
%
% Following the standard definition of local SWSSB~\cite{divi2026local, liu2026local, zhang2026local}, we are interested in the long-distance behavior of both quantities as the boundary of $A$ moves away from the encoding site. 
% \suggestion{We take $A$ to be a window of radius $R$ around $i$, first take the thermodynamic limit $N\to\infty$ at fixed $R$, and assume that the limits of $f_A(h_i)$ and $\ell_{Q,A}(h_i)$ exist. The second limit, $R\to\infty$, then exists automatically: by the data-processing inequalities, enlarging $A$ can only increase $F_Q(\sigma_A,h_i)$ and decrease $f_A(h_i)$, so along any nested sequence of regions both the QFI loss and the local fidelity correlator are nonincreasing and, being nonnegative, converge. Equation~\eqref{eq:bounds} then gives}{}
%Finally, taking $A$ to be a window of radius $R$ around $i$ and assuming well-defined limits for $\ell_{Q,A}(h_i)$ and $f_A(h_i)$ as $N\to\infty$ followed by $R\to\infty$, Eq.~\eqref{eq:bounds} yields that they have equivalent long-distance behaviors in the limit of large $|A|$: 
Finally, taking $A$ to be a window of radius $R$
centered at $i$ and assuming well-defined limits for $\ell_{Q,A}(h_i)$ and $f_A(h_i)$ as $N\to\infty$ followed by $R\to\infty$,
we obtain from Eq.~\eqref{eq:bounds}
% By the data-processing inequalities, enlarging $A$ can only increase $F_Q(\sigma_A,h_i)$ and decrease $f_A(h_i)$, so both the QFI loss and the local fidelity correlator are nonincreasing in $R$ and, being nonnegative, converge as $R\to\infty$;
%Following the standard definition of local SWSSB~\cite{}, we are interested in the long-range  behavior  as the boundary of $A$ moves away from the encoding site, $\mathrm{dist}(i,\partial A)\to\infty$. For each finite $A$, we first take the thermodynamic limit $N\to\infty$ and assume that the limits of $f_A(h_i)$ and $\ell_{Q,A}(h_i)$ exist. The second limit $\mathrm{dist}(i,\partial A)\to\infty$ then exists automatically. Enlarging $A$ can only increase $F_Q(\sigma_A,h_i)$ and decrease $f_A(h_i)$, by the data-processing inequalities, so both the QFI loss and the local fidelity correlator are nonincreasing in $A$ and, being nonnegative, converge. Equation~\eqref{eq:bounds} then gives\CL{use R}
\begin{equation*}
  \lim_{R\to\infty}\lim_{N\to\infty}\ell_{Q,A}(h_i)>0
  \;\Longleftrightarrow\;
  \lim_{R\to\infty}\lim_{N\to\infty}f_A(h_i)>0 .
  %\nonumber
\end{equation*}
This establishes that, at long distances, the QFI loss and the local fidelity correlator are equivalent order parameters of local SWSSB.

The QFI loss gives local SWSSB an operational meaning in quantum metrology: a measurement confined to a local subsystem  $A$ misses $4\ell_{Q,A}(h_i)$ of the global QFI, which is nonvanishing in a state with local SWSSB even for large $A$. 
% In a state with local SWSSB, this loss survives as $R\to\infty$.
% , so attaining the optimal sensitivity to a local charged rotation requires access beyond any finite region.
% 
%In a state with local SWSSB, this loss survives as $R\to\infty$, so the sensitivity to a local charged rotation is irreducibly nonlocal. 
Alternatively, by the convex-roof characterization of the QFI~\cite{toth2013extremal, yu2013quantum}, the QFI loss equals the classical fluctuation of $h_i$ in $\sigma_A$, i.e., the variance of $\langle h_i\rangle$ over the members of a pure-state decomposition of $\sigma_A$, maximized over decompositions~\cite{supp}. 

{\it Examples.}---We now present examples of three families of strongly symmetric states that illustrate how the exterior QFI loss characterizes their local SWSSB. 
% , showing how the QFI loss simplifies calculations and offers a metrological perspective on local SWSSB.

\begin{figure*}[t]
\includegraphics[width=\textwidth]{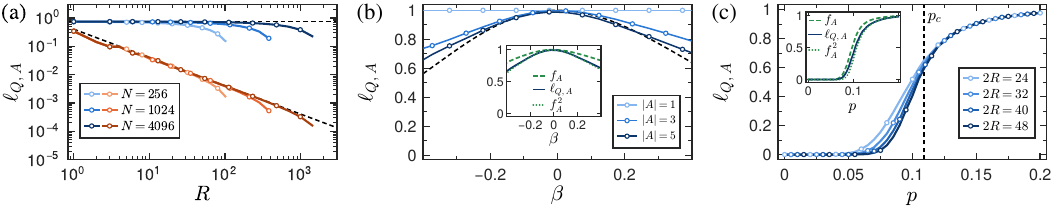}
\caption{Exterior QFI loss $\ell_{Q,A}$ in three families of strongly symmetric states.
(a)~Gaussian fermions at filling $\nu=1/4$ versus window radius $R$: ground states of a random quadratic GOE Hamiltonian (blue, disorder-averaged) and a one-dimensional free-fermion chain (orange), with dashed lines marking the analytical predictions $4\nu(1-\nu)$ and $4/(\pi^2R)$.
%(a)~Gaussian fermions at filling $\nu=1/4$.
% with % $h_i=c_i+c_i^\dagger$:
% $\ell_{Q,A}(h_i)$ versus the radius $R$ of the subsystem $A$ centered on $i$, for different system sizes $N$.
%for system sizes $N=256$, $1024$, and $4096$ (light to dark).
%Blue: ground state of a random quadratic Hamiltonian, averaged over realizations; the upper dashed line marks its analytical saturation value $4\nu(1-\nu)$ for $N\to\infty$. Orange: ground state of free fermions on a one-dimensional tight-binding chain with antiperiodic boundary conditions; the lower dashed line marks the analytical prediction $4/(\pi^2R)$. 
% Both states have $\ell_{Q,A}(h_i)=f_A(h_i)^2$ exactly, saturating the lower bound in Eq.~\eqref{eq:bounds}. 
(b)~Eigenstates of the nonintegrable $J_1$-$J_2$ XXZ chain for $N=22$: $\ell_{Q,A}(X_i)$ versus the inverse temperature $\beta$ for contiguous subsystems $A$ of size $|A|$ centered on $i$.  
%of each eigenstate  %for different sizes $|A|$ of a contiguous subsystem $A$ centered on $i$. 
Solid lines: averages over eigenstates in bins of width $0.05$ (for $|A|=1$, $\sigma_A=I/2$ throughout this sector, so $\ell_{Q,A}(X_i)=1$ identically). The dashed line marks the lower bound in Eq.~\eqref{eq:thermal_bound}. Inset: bounds on the QFI loss by the local fidelity correlator in Eq.~\eqref{eq:bounds} for $|A|=5$.
%(b)~Eigenstates of the nonintegrable $J_1$-$J_2$ XXZ chain with $J_2/J_1=\Delta=1/2$, in the sector $S^z=0$, with $h_i=X_i$: $\ell_{Q,A}(X_i)$ for a subsystem $A$ of three sites centered on $i$ versus the inverse temperature $\beta$ of each eigenstate for different system sizes $N$.
%for $N=12$, $14$, $16$, and $18$ (light to dark).
%Lines: averages over eigenstates in bins of width $0.05$; gray dots: individual eigenstates for $N=18$. The dashed line marks the lower bound in Eq.~\eqref{eq:thermal_bound} at N = 18.
%Inset: bounds on the QFI loss by the local fidelity correlator in Eq.~\eqref{eq:bounds} for $N=18$.
(c)~Two-dimensional decohered Ising model: $\ell_{Q,A}(Z_i)$ versus the error probability $p$. %for square subsystems $A$ of side length $2R$, %$2R=24$, $32$, $40$, and $48$ (light to dark), 
 % with $i$ at one of the four central sites.
The dashed line marks the Nishimori point $p_c\simeq0.109$~\cite{hasenbusch2008multicritical,wan2025revisiting}. Inset: bounds on the QFI loss by the local fidelity correlator in Eq.~\eqref{eq:bounds} for $2R=48$.}
  \label{fig:examples}
\end{figure*}

%\begin{figure}[t]
%\includegraphics[width=0.48\textwidth]{fig2.pdf}
%\caption{Exterior QFI loss in two families of strongly symmetric states. (a)~Gaussian fermions at filling $\nu=1/4$ with $h_i=c_i+c_i^\dagger$: $\ell_{Q,A}(h_i)$ versus the radius $R$ of the subsystem $A$ centered on $i$, for different system sizes $N$.
%for system sizes $N=256$, $1024$, and $4096$ (light to dark).
%Blue: ground state of a quadratic Hamiltonian drawn from the GOE, averaged over realizations; the upper dashed line marks its analytical saturation value $4\nu(1-\nu)$ for $N\to\infty$. Orange: ground state of free fermions on a one-dimensional tight-binding chain with antiperiodic boundary conditions; the lower dashed line marks the analytical prediction $4/(\pi^2R)$. Both states have $\ell_{Q,A}(h_i)=f_A(h_i)^2$ exactly, saturating the lower bound in Eq.~\eqref{eq:bounds}.  (b)~Two-dimensional decohered Ising model: $\ell_{Q,A}(Z_i)$ versus the error probability $p$ for square subsystems $A$ of side length $2R$,%$2R=24$, $32$, $40$, and $48$ (light to dark),  embedded in the infinite lattice, with $i$ at one of the four central sites. Each point averages $10^4$ disorder samples. The dashed line marks the Nishimori point $p_c\simeq0.109$~\cite{hasenbusch2008multicritical,wan2025revisiting}. Inset: bounds on the QFI loss by the local fidelity correlator in Eq.~\eqref{eq:bounds} for $2R=48$.}
 % \label{fig:examples}
%\end{figure}

(i) Gaussian fermions:  We first consider strongly symmetric fermionic Gaussian states with $U(1)$ particle-number conservation, which are completely determined by their correlation matrix $C_{jk}=\mathrm{Tr}(\rho\,c_j^\dagger c_k)$; their reduced states remain Gaussian with correlation matrix $C_A=C|_{A\times A}$.
%We first consider fermionic Gaussian states with a conserved particle number that are strongly $U(1)$ symmetric. Gaussian states are completely determined by their correlation matrix $C_{jk}=\mathrm{Tr}(\rho\,c_j^\dagger c_k)$, and their reduced states remain Gaussian, with correlation matrix $C_A$, the submatrix of $C$ with $j,k\in A$. %Strong U(1) symmetry requires the particle-number variance $\mathrm{Tr}[C(I-C)]$ to vanish, so that $C^2=C$ and $\rho$ is a Slater determinant.
%For the charged probe $h_i=c_i+c_i^\dagger$~\footnote{Fermion-parity superselection forbids $e^{-i\theta h_i}$ alone, but encoding via the parity-even generator $i(r+r^\dagger)h_i$ with a maximally mixed ancillary mode $r$ leaves all QFIs unchanged~\cite{supp}.}, diagonalizing $C_A$ factorizes $\sigma_A$ into independent modes and Eq.~\eqref{eq:harmonic} yields
We choose the charged generator $h_i=c_i+c_i^\dagger$~\footnote{Fermion-parity superselection forbids $e^{-i\theta h_i}$ alone, but encoding via the parity-even generator $i(r+r^\dagger)h_i$ with a maximally mixed ancillary mode $r$ leaves all QFIs unchanged~\cite{supp}.}.  %We then diagonalize $C_A$. In its eigenbasis, $\sigma_A$ factorizes into independent fermionic modes, and $h_i$ connects only configurations that differ in the occupation of a single mode. Inserting this structure into the spectral representation of the QFI in Eq.~\eqref{eq:QFI} gives $F_Q(\sigma_A,h_i)=4[(I-2C_A)^2]_{ii}$. Applying the same formula to the global state and subtracting gives ~\cite{supp}
In the eigenbasis of $C_A$, $\sigma_A$ factorizes into independent fermionic modes and $h_i$ changes single-mode occupations; evaluating Eq.~\eqref{eq:harmonic} yields~\cite{supp}
\begin{equation}
  \ell_{Q,A}(h_i)=4\big[C_A(I-C_A)\big]_{ii}=4\sum_{j\in B}|C_{ij}|^2 ,
  \label{eq:gauss}
\end{equation}
where the second equality uses $C^2=C$ enforced by strong $U(1)$ symmetry.
%where the second equality uses $C^2=C$ since strong $U(1)$ symmetry requires the Gaussian fermions to be pure.
The QFI loss thus collects the single-particle correlations of site $i$ that leak out of $A$, and it requires only one row of $C$, enabling efficient numerics.
%which makes numerical calculations efficient.
Moreover, every $U(1)$ strongly symmetric Gaussian fermionic state has $\ell_{Q,A}(h_i)=f_A(h_i)^2$, saturating the lower bound in Eq.~\eqref{eq:bounds}~\cite{supp}.

%we consider two examples in Ref~\cite{divi2026local}
Consider now the ground state at filling $\nu$ of a random quadratic Hamiltonian $\mathcal{H}=\sum_{jk}J_{jk}c_j^\dagger c_k$ with $J$ drawn from the Gaussian orthogonal ensemble (GOE)~\cite{divi2026local}. Averaging over its Haar-random eigenvectors gives a thermodynamic-limit QFI loss of $4\nu(1-\nu)>0$ for any finite $A$~\cite{supp}, while $|C_{ij}|=O(N^{-1/2})$ ($i\neq j$) rules out conventional charged long-range order; this pure state thus exhibits local SWSSB.
%We consider the ground state at filling $\nu$ of a random quadratic Hamiltonian $\mathcal{H}=\sum_{jk}J_{jk}c_j^\dagger c_k$ with $J$ drawn from the Gaussian orthogonal ensemble (GOE)~\cite{divi2026local}. Averaging over its Haar-random eigenvectors gives a thermodynamic-limit QFI loss of $4\nu(1-\nu)$ for any finite $A$~\cite{supp}; since $|C_{ij}|=O(N^{-1/2})$ ($i\neq j$), this pure state exhibits local SWSSB.
%We consider the ground state of a random quadratic Hamiltonian $\mathcal{H}=\sum_{jk}J_{jk}c_j^\dagger c_k$ with $J$ drawn from the Gaussian orthogonal ensemble (GOE)~\cite{divi2026local}.
%Evaluating the Haar average over its eigenvectors~\cite{supp}, we find that, in the thermodynamic limit, the disorder-averaged QFI loss at filling  $\nu$ equals $4\nu(1-\nu)$ for every finite window $A$. %, and individual realizations concentrate around this value.
%Since its charged correlations $C_{ij}$ are only $O(N^{-1/2})$, this pure state has local SWSSB. 
By contrast, in the one-dimensional free Fermi gas, $|C_{ij}|=|\sin(k_Fr)|/(\pi r)$ ($r=|i-j|$), so Eq.~\eqref{eq:gauss} gives $\ell_{Q,A}(h_i)=4/(\pi^2R)+O(R^{-2})$ for a window of radius $R$ around $i$ at any filling $0<\nu<1$~\cite{supp}. The loss thus vanishes as $R\to\infty$ (matching the $R^{-1}$ decay of the local R\'enyi-1 correlator~\cite{divi2026local}), showing no local SWSSB, whereas $f_A=\sqrt{\ell_{Q,A}}\propto R^{-1/2}$ decays with a different power. Exact numerics up to system size  $N=4096$ confirm both predictions [Fig.~\ref{fig:examples}(a)].

(ii) Thermal eigenstates: It has been argued that pure states obeying the eigenstate thermalization hypothesis (ETH) have local SWSSB~\cite{divi2026local}. Here we give an explicit lower bound on their QFI loss, which establishes local SWSSB in these states. 
%We next establish local SWSSB in states obeying the eigenstate thermalization hypothesis (ETH)~\cite{divi2026local} via an explicit lower bound on their QFI loss.
Consider a finite-energy-density eigenstate $|\psi\rangle$  in a fixed symmetry sector of a local many-body 
Hamiltonian $\mathcal{H}$ with conserved charge $\mathcal{Q}$, and let $\gamma=e^{-\beta \mathcal{K}}/\mathrm{Tr}\,e^{-\beta \mathcal{K}}$ be the Gibbs state with $\mathcal{K}=\mathcal{H}-\mu \mathcal{Q}$, where the inverse temperature $\beta$ and chemical potential $\mu$ are fixed by the energy and charge densities of $|\psi\rangle$~\footnote{For a discrete symmetry group, the symmetry sector does not fix any local charge density, so $\mu=0$ and $\mathcal{K}=\mathcal{H}$.}.
%Consider a finite-energy-density eigenstate $|\psi\rangle$ of a local Hamiltonian $H$ that commutes with symmetry charge $Q$,
% \textcolor{red}{commutes with a $U(1)$? charge $Q$ (?) note $U_g$ is ill defined. }
%lying in a fixed symmetry sector, and let $\gamma=e^{-\beta K}/\mathrm{Tr}\,e^{-\beta K}$ be the Gibbs state with the same energy and charge densities, where $K=H-\mu Q$ with $Q$ the conserved charge~\footnote{For a discrete symmetry group, such as $\mathbb{Z}_2$, the symmetry sector does not fix any local charge density, so no chemical potential is needed and $K=H$.}. 
Assuming subsystem ETH~\cite{garrison2018does,dymarsky2018subsystem}, $\sigma_A$ converges to the reduced state $\gamma_A$ of $\gamma$ for every fixed window in the thermodynamic limit. Since $h_i$ acts within $A$, the data-processing inequality gives $F_Q(\gamma_A,h_i)\le F_Q(\gamma,h_i)$, and Eq.~\eqref{eq:harmonic} applied to $\gamma$ yields%~\footnote{} %~\cite{supp}
\begin{equation}
  \ell_{Q,A}(h_i)\ge\sum_{m,n}p_n\,\mathrm{sech}^2\frac{\beta(E_m-E_n)}{2}\,
  |\langle m|h_i|n\rangle|^2,
 % =\int\frac{d\omega}{2\pi}S_h(\omega)\,\mathrm{sech}^2\frac{\beta\omega}{2},
  \label{eq:thermal_window}
\end{equation}
where $E_n$ and $|n\rangle$ are the eigenvalues and eigenstates of $\mathcal{K}$, and $p_n\propto e^{-\beta E_n}$. 
%The right-hand side can be written as $\int\frac{d\omega}{2\pi}S_h(\omega)\,\mathrm{sech}^2(\beta\omega/2)$, where $S_h(\omega)=\int dt\,e^{i\omega t}\langle h_i(t)h_i\rangle_\gamma$ is the dynamical structure factor of the probe in the thermal state % so that the QFI loss and can thus be measured in standard spectroscopic experiments, as the QFI of thermal states~\cite{hauke2016measuring, scheie2021witnessing}.
The right-hand side equals $\int\frac{d\omega}{2\pi}S_h(\omega)\,\mathrm{sech}^2(\beta\omega/2)$, where $S_h(\omega)=\int dt\,e^{i\omega t}\langle h_i(t)h_i\rangle_\gamma$ is the thermal dynamical structure factor,  allowing $\ell_{Q,A}(h_i)$ to be lower-bounded (and directly measured for large $A$~\cite{supp}) in spectroscopic experiments, like the thermal QFI~\cite{hauke2016measuring,scheie2021witnessing}.

%where $E_n$ and $|n\rangle$ are the eigenvalues and eigenstates of $K$, $p_n\propto e^{-\beta E_n}$, and $S_h(\omega)=\int dt\,e^{i\omega t}\langle h_i(t)h_i\rangle_\gamma$ is the dynamical structure factor of the probe. The bound can thus be measured spectroscopically, as can the QFI of thermal states~\cite{hauke2016measuring,scheie2021witnessing}.

To obtain an explicit lower bound, we write the right-hand side of Eq.~\eqref{eq:thermal_window} as an average over the transition frequencies of the probe, $\ell_{Q,A}(h_i)\geq\langle h_i^2\rangle\,\mathbb E_q\big[\mathrm{sech}^2(\beta\omega/2)\big]$, where $\omega$ is distributed according to $q(\omega)=\langle h_i^2\rangle^{-1}\sum_{m,n}p_n|\langle m|h_i|n\rangle|^2\,\delta(\omega-E_m+E_n)$ and $\langle\cdot\rangle$ denotes the expectation value in $|\psi\rangle$. Since $\mathrm{sech}^2(\beta\sqrt x/2)$ is convex in $x$, Jensen's inequality gives ~\cite{supp}
\begin{equation}
  \ell_{Q,A}(h_i)\geq\langle h_i^2\rangle\,\mathrm{sech}^2\frac{\beta\bar\omega_i}{2},
  \label{eq:thermal_bound}
\end{equation}
where $\bar\omega_i^2=\langle\dot h_i^{\,2}\rangle/\langle h_i^2\rangle$ defines the root-mean-square transition frequency $\bar\omega_i$ of the probe, with $\dot h_i=i[\mathcal{K},h_i]$~\footnote{The lower bounds in Eqs.~\eqref{eq:thermal_window} and~\eqref{eq:thermal_bound} rely on the convergence $\sigma_A\to\gamma_A$ and therefore hold in the thermodynamic limit, not necessarily at finite system size.}.  Its right-hand side depends only on local expectation values and is nonzero at any finite temperature whenever $\langle h_i^2\rangle>0$, so the loss survives as $R\to\infty$. Unless the symmetry is broken in the conventional sense, which does not occur at sufficiently high temperature, a strongly symmetric thermal eigenstate therefore has local SWSSB. 

Numerics for the % for eigenstates of the
nonintegrable $J_1$-$J_2$ XXZ chain with  $J_2/J_1 = 1/2$ and anisotropy $\Delta = 1/2$~\cite{SantosRigol2010,TorresHerrera2014} in the magnetization $S^z=0$ and zero-momentum sector, using the probe $h_i = X_i$ [Fig.~\ref{fig:examples}(b); details in~\cite{supp}] show good agreement with Eq.~\eqref{eq:thermal_bound} at high temperatures. (We attribute slight dips below the bound to finite-$N$ deviations of $\sigma_A$ from $\gamma_A$, i.e., deviations from ETH, which should vanish for large $N$). By the local equivalence of ensembles~\cite{lima1972equivalence,brandao2015equivalence,muller2015thermalization}, the same lower bound applies to the strongly symmetric canonical Gibbs state $Pe^{-\beta \mathcal{H}}P/\mathrm{Tr}(Pe^{-\beta \mathcal{H}})$, with $P$ the projector onto  a sector of the symmetry $\mathcal{Q}$.

(iii) Decohered Ising model: In Fig.~\ref{fig:examples}(c), we show the exterior QFI loss for the two-dimensional $\mathbb{Z}_2$ decohered Ising model, a canonical model exhibiting an SWSSB transition~\cite{lee2023quantum,lessa2025strong}. Here an initial paramagnetic product state $|+\rangle^{\otimes N}$ on the square lattice undergoes nearest-neighbor Ising dephasing $\mathcal E_{jk}[\rho]=(1-p)\rho+p\,Z_jZ_k\rho Z_jZ_k$ ($p\le1/2$), yielding a state strongly symmetric under global spin-flips $\prod_j X_j$. A mapping to the random-bond Ising model on the Nishimori line
% which has close connections to decoding in surface codes~\cite{lee2023quantum,fan2024diagnostics}, 
gives a critical error rate $p_c\simeq0.109$~\cite{hasenbusch2008multicritical,lessa2025strong,wan2025revisiting}, above which the state exhibits global SWSSB and hence local SWSSB~\cite{divi2026local}. Using the probe $h_i=Z_i$ on square windows $A$ of length $2R$ centered around $i$ in the infinite lattice (details in \cite{supp}), our numerics capture the transition at $p_c$ and satisfy the two-sided bounds~\eqref{eq:bounds} across all $p$. Moreover, we show in~\cite{supp} that in this model $\ell_{Q,A}(Z_i)$ has a direct interpretation as the uncertainty (average conditional variance) in the spin $X_i$ given the surrounding $X$-basis measurement record on $A\setminus\{i\}$: as $R\to\infty$, this uncertainty vanishes below $p_c$, recovering the global QFI, whereas a finite uncertainty survives above $p_c$.

{\it Single-site erasure and global SWSSB.}---Beyond local SWSSB, one may ask whether the QFI loss also probes global SWSSB, which is diagnosed by a nonvanishing long-range two-point fidelity correlator $f_{ij}(h,\tilde h)\equiv F(\rho,h_i\tilde h_j\rho\,\tilde h_jh_i)$ with  % that remains nonzero as $|i-j|\to\infty$
vanishing $\mathrm{Tr}(\rho h_i\tilde h_j)$, where $h_i\tilde h_j$ has a charge-neutral component under the symmetry transformations. The exterior loss introduced above cannot serve this purpose: it only detects local SWSSB, which is necessary but insufficient for global SWSSB~\cite{divi2026local,zhang2026local,liu2026local}.
% as an order parameter for local SWSSB, it provides only a necessary but insufficient condition for global SWSSB order~\cite{divi2026local,zhang2026local,liu2026local}.
%The exterior loss introduced above cannot probe global SWSSB: being equivalent to the local fidelity correlator, it is an order parameter for local SWSSB, which is only a necessary condition for global SWSSB~\cite{Divi2026}.
For instance, the random Gaussian state and thermal eigenstates discussed above exhibit local SWSSB yet are pure, so $f_{ij}(h,\tilde h)=|\mathrm{Tr}(\rho h_i\tilde h_j)|$; in the absence of ordinary symmetry breaking, this vanishes at large separation, ruling out global SWSSB.
To probe global SWSSB using our metrological framework, we instead erase a single site $j$ far from $i$, retaining its complement $\bar j$, and study the single-site loss $\ell_{Q,\bar j}(h_i)=\tfrac14[F_Q(\rho,h_i)-F_Q(\sigma_{\bar j},h_i)]$, with $\sigma_{\bar j}=\mathrm{Tr}_j\,\rho$.
% measures the sensitivity lost when only site $j$ becomes inaccessible.

%We now show that the single-site loss and the two-point fidelity correlator bound each other: %at any system size
%equation
%where the maxima run over Hermitian operators on site $j$ with $\|\tilde h_j\|_\infty\le1$, and $d_j$ is the Hilbert-space dimension of site $j$. To see this, we apply Eq.~\eqref{eq:bounds} to the retained region $\bar j$, which bounds $\ell_{Q,\bar j}(h_i)$ from below by $f_{\bar j}(h_i)^2$ and from above by $\|h_i\|_\infty f_{\bar j}(h_i)$, with $f_{\bar j}(h_i)=F(\sigma_{\bar j},h_i\sigma_{\bar j}h_i)$. It remains to compare this local fidelity correlator with the two-point one. Tracing out $j$ maps $\rho$ to $\sigma_{\bar j}$ and $h_i\tilde h_j\rho\,\tilde h_jh_i$ to an operator bounded by $\|\tilde h_j\|_\infty^2h_i\sigma_{\bar j}h_i$, so the data-processing inequality and the monotonicity of the fidelity give $f_{ij}(h_i,\tilde h_j)\le\|\tilde h_j\|_\infty f_{\bar j}(h_i)$~\cite{Divi2026}. Conversely, $f_{\bar j}(h_i)$ can be written as an overlap in a purification of $\rho$, maximized over operators of norm at most one acting on site $j$ and the purifying system. Expanding such an operator in the $d_j^2$ matrix units of site $j$, each of which splits into two Hermitian parts, gives $f_{\bar j}(h_i)\le d_j^2\max_{\tilde h_j}f_{ij}(h_i,\tilde h_j)$ (Appendix~\ref{app:single}).

We show that the single-site loss and the two-point fidelity correlator also bound each other: %at any system size
\begin{equation}
  \thickmuskip=3mu
  \max_{\tilde h}f_{ij}(h,\tilde h)^2\le\ell_{Q,\bar j}(h_i)\le d^2\|h_i\|_\infty\max_{\tilde h}f_{ij}(h,\tilde h),
  \label{eq:single_bound}
\end{equation}
where the maxima run over Hermitian operators $\tilde h$ on site $j$ with $\|\tilde h\|_\infty\le1$, and $d$ denotes the local Hilbert-space dimension. The lower bound holds for each $\tilde h$: %, $f_{ij}(h,\tilde h)^2\le\|\tilde h\|_\infty^2\,\ell_{Q,\bar j}(h_i)$: 
tracing out $j$ maps $\rho$ to $\sigma_{\bar j}$ and $h_i\tilde h_j\rho\,\tilde h_jh_i$ to an operator bounded by $\|\tilde h\|_\infty^2h_i\sigma_{\bar j}h_i$, so the data-processing inequality and the monotonicity of fidelity give $f_{ij}(h,\tilde h)\le\|\tilde h\|_\infty f_{\bar j}(h_i)$, %~\cite{Divi2026}, and 
and Eq.~\eqref{eq:bounds} with $A=\bar j$ gives $f_{\bar j}(h_i)^2\le\ell_{Q,\bar j}(h_i)$. The upper bound requires maximization, because the single-site loss detects correlations of $h_i$ with every operator at $j$~\cite{supp}.

Assuming that $\ell_{Q,\bar j}(h_i)$ and $\max_{\tilde h}f_{ij}(h,\tilde h)$ have well-defined limits as $|i-j|\to\infty$, taken after the thermodynamic limit, Eq.~\eqref{eq:single_bound} shows that one of these limits is nonzero if and only if the other is. Moreover, a nonzero maximum is attained only by operators $\tilde h$ for which $h_i\tilde h_j$ has a charge-neutral component, because any charged component maps the support of $\rho$ into its orthogonal complement and does not contribute to $f_{ij}$. In the absence of ordinary charged long-range order, the single-site loss at long distances is therefore a faithful diagnostic of global SWSSB, equivalent to the two-point fidelity correlator. Intuitively, the strong symmetry fixes only the total charge, so erasing site $j$ leaves the charge of the retained region uncertain up to the charge at $j$. With global SWSSB, moving a charge between $i$ and $j$ leaves the state partially indistinguishable from the original, so this uncertainty limits the precision with which the rotation at $i$ can be estimated, even at arbitrarily large separation. For the pure states discussed above, in contrast, the single-site loss vanishes at large separation, although their exterior loss does not. Examples of single-site erasure are given  in the Supplemental Material~\cite{supp}.

{\it Discussion and outlook.}---%Our work has identified a novel form of ergodicity-breaking transition in quantum many-body dynamics
%we strength that the exterior QFI loss can be locally detacable for a strong symmetric state, whether SWSSB or not. A non-zero QFI loss means
In this work, we have established a direct connection between SWSSB and quantum metrology, revealing an operational meaning via the QFI erasure loss: 
SWSSB precludes optimal parameter estimation of a local charged rotation once part of the system becomes inaccessible.
%For estimating a local charged rotation, the optimal sensitivity is quantified by the QFI,
%while strong symmetry fixes the global QFI at the pure-state value $4\,\mathrm{Tr}(\rho h_i^2)$,  
%SWSSB prevents subsystem measurements from recovering the full global QFI once part of the system becomes inaccessible. 
By proving two-sided bounds with fidelity correlators that diagnose SWSSB, we establish that the QFI loss serves as an equivalent probe: the exterior loss and single-site loss detect local and global SWSSB respectively. We demonstrate this correspondence across Gaussian fermions, thermal eigenstates, and decohered spin systems, and generalize our framework to compact non-Abelian symmetry groups (End Matter), where we show the QFI loss is isotropic within each irreducible multiplet of charged operators, as well as to a multiparameter estimation setting.
%For Abelian symmetries, the lost sensitivity is fully restored by learning the charge of the erased region, which fixes the charge of $A$, so local SWSSB means that a charge change produced by $h_i$ cannot be distinguished from charge fluctuations across the boundary of $A$, however large $A$ is.

Moving forward, while our analysis has focused on on-site symmetries, it would be interesting to generalize our framework to higher-form symmetries~\cite{zhang2025strong,sala2024spontaneous,sohal2025noisy, wang2025intrinsic,ellison2025toward,lessa2025higher}  by replacing single-site probes with extended loop generators. 
%Regarding symmetry-breaking patterns, another open question is how our diagnostic resolves partial SWSSB, in which a strong symmetry breaks only down to a nontrivial subgroup~\cite{sala2026climbing}\CL{cite to appear}. 
% Turning to nonequilibrium dynamics, since our thermal-eigenstate bound carries over to subsystems that thermalize after quenching a symmetric initial product state, the QFI loss can directly track the dynamical buildup of local SWSSB. Extending this dynamical perspective to monitored circuits, 
Turning to nonequilibrium dynamics, one could study charge sharpening in monitored quantum circuits, which is closely related to the dynamical buildup of SWSSB~\cite{agrawal2022entanglement,barratt2022transitions,singh2026mixed,vijay2025holographically,zerba2025strong}, via our framework of QFI loss.
% , could complement recent studies of quantum metrology and Fisher information in monitored dynamics~\cite{paviglianiti2023multipartite,difresco2024metrology,lirasolanilla2025multipartite}
% by characterizing charge-sharpening transitions via the QFI loss. 
Finally, motivated by recent experimental observations of SWSSB~\cite{wang2026observation,wei2026strong}, it would be worthwhile to explore practical implementations of our metrological diagnostic on programmable quantum simulators and spectroscopic platforms.

%Moreover, given the close connection between SWSSB and charge sharpening in monitored quantum circuits~\cite{}, our results offer a route to probing charge-sharpening transitions via local quantum parameter estimation, whose metrological characterization remains largely unexplored.
%In unitary dynamics, since our thermal-eigenstate analysis carries over to subsystems that thermalize after quenching a symmetric initial product state, the QFI loss also provides a natural tool to track the dynamical emergence of local SWSSB.  Finally, motivated by recent experimental observations of SWSSB~\cite{}, it would be worthwhile to explore practical implementations of our metrological diagnostic on programmable quantum simulators and spectroscopic platforms.
%Finally, motivated by recent experimental observations of SWSSB~\cite{}, it would be worthwhile to explore how our metrological diagnostic can be implemented in cold-atom and superconducting quantum simulators, or via spectroscopic measurements in thermal systems.

%\CL{SPT? detect other phases?}

%charge sharpening MIPT, connection with SWSSB

\begin{acknowledgments}
\textit{Acknowledgments.}---W.~W.~H.~is supported by the Singapore National Research Foundation (NRF) Fellowship NRF-NRFF15-2023-0008 and through the National Quantum Office, hosted in A*STAR, under its Centre for Quantum Technologies Funding Initiative (S24Q2d0009) and Advanced Quantum Algorithms and Solutions Funding initiative (S25Q9DA001 and S25Q9DA002). 

\textit{AI usage statement.}---The authors used ChatGPT (OpenAI), Claude (Anthropic), and Gemini (Google) to assist with language editing, checking analytical derivations, developing numerical code, and preparing figures. The authors directed the use of these tools, independently verified the analytical and numerical results, and take full responsibility for the content of the manuscript.

\textit{Note added.}---During the completion of this work, a related preprint~\cite{yin2026quantum} appeared, which discusses the QFI deficit as a diagnostic for SWSSB in systems with $\mathbb{Z}_2$ strong symmetry. Our results agree where they overlap, and C.L. thanks Zhang-Chi Yin and Wei Zheng for helpful discussions.

\end{acknowledgments}

\bibliography{biblio}

 \section{End matter}
{\it Non-Abelian symmetries.}---In the main text we analyzed the QFI loss for Abelian symmetries. Here, we extend our framework to non-Abelian symmetries and show that, unlike the fidelity correlator, the QFI loss is isotropic within each irreducible multiplet. For a compact non-Abelian group $G$ acting via $U_g=\bigotimes_x u_x(g)$, the charged operators at site $i$ decompose into multiplets: we consider orthonormal Hermitian operator sets $\{h_i^\mu\}_{\mu=1}^{d_\lambda}$ 
%[$\mathrm{Tr}(h_i^\mu h_i^\nu)=\delta^{\mu\nu}$]
transforming under a real irreducible representation $D^\lambda(g)$, %$D^\lambda(g)\in O(d_\lambda)$,
\begin{equation}
  u_i(g)h_i^\mu u_i(g)^\dagger=\sum_\nu D^\lambda_{\nu\mu}(g)\,h_i^\nu .
  \label{eq:EM_multiplet}
\end{equation}
Since the local fidelity correlator of a single component $h_i^\mu$ is in general basis dependent, local SWSSB in the multiplet $\lambda$ is defined through the  fidelity correlator maximized over normalized combinations~\cite{divi2026local}, $f_A^\lambda=\max_{|c|=1}f_A(c\cdot h_i)$, where $c\in\mathbb R^{d_\lambda}$ and $c\cdot h_i\equiv\sum_\mu c_\mu h_i^\mu$~\footnote{Reference~\cite{divi2026local} maximizes over complex combinations, which can increase $f_A^\lambda$ by at most a factor of $\sqrt2$ and leaves the criterion unchanged.}. As in the main text, the state has local SWSSB in $\lambda$ if $f_A^\lambda$ remains nonzero as the size of $A$ grows after $N\to\infty$, while ordinary charged long-range order is absent.

Before applying our framework, we first prove that the QFI loss is isotropic within a multiplet,
\begin{equation}
  \ell_{Q,A}(c\cdot h_i)=\ell_{\lambda,A}\qquad\text{for all }c\in\mathbb R^{d_\lambda},\ |c|=1,
  \label{eq:EM_iso}
\end{equation}
where $\ell_{\lambda,A}$ denotes the QFI loss of the multiplet $\lambda$, which is the same for all its components $h_i^\mu$. 
By the spectral representation of the QFI in Eq.~\eqref{eq:QFI}, $F_Q(\tau,h)$ is quadratic in the matrix elements of $h$, so $\ell_{Q,A}(c\cdot h_i)=\frac{1}{4}[F_Q(\rho,c\cdot h_i)-F_Q(\sigma_A,c\cdot h_i)]=c^T M c$ for a real symmetric matrix $M$ . Strong symmetry of $\rho$ implies $U_g\rho U_g^\dagger=\rho$ and $u_A\sigma_A u_A^\dagger=\sigma_A$ with $u_A\equiv\bigotimes_{x\in A}u_x(g)$. For $i\in A$, unitary invariance of the QFI together with Eq.~\eqref{eq:EM_multiplet} yields $F_Q(\sigma_A,c\cdot h_i)=F_Q(u_A\sigma_A u_A^\dagger,u_A(c\cdot h_i)u_A^\dagger)=F_Q(\sigma_A,(D^\lambda(g)c)\cdot h_i)$, and similarly for $F_Q(\rho,c\cdot h_i)$. Invariance of $\ell_{Q,A}(c\cdot h_i)$ under $c\mapsto D^\lambda(g)c$ then gives $D^\lambda(g)^T M D^\lambda(g)=M$; since $D^\lambda(g)\in O(d_\lambda)$ by the orthonormality of $\{h_i^\mu\}$, this implies $[M,D^\lambda(g)]=0$. Each eigenspace of $M$ in $\mathbb{R}^{d_\lambda}$ is therefore $G$-invariant, so irreducibility of $D^\lambda$ forces $M=\ell_{\lambda,A}I_{d_\lambda}$, proving Eq.~\eqref{eq:EM_iso}.

%$F_Q(\rho,h)$ is quadratic in the matrix elements of $h$, so $\ell_{Q,A}(c\cdot h_i)=\frac{1}{4}[F_Q(\rho,c\cdot h_i)-F_Q(\sigma_A,c\cdot h_i)]$ is a quadratic form in $c\in\mathbb{R}^{d_\lambda}$. Strong symmetry of $\rho$ implies $U_g\rho U_g^\dagger=\rho$ and $u_A\sigma_A u_A^\dagger=\sigma_A$ with $u_A\equiv\bigotimes_{x\in A}u_x(g)$. For $i\in A$, unitary invariance of the QFI together with Eq.~\eqref{eq:EM_multiplet} yields $F_Q(\sigma_A,c\cdot h_i)=F_Q(u_A\sigma_A u_A^\dagger,u_A(c\cdot h_i)u_A^\dagger)=F_Q(\sigma_A,(D^\lambda(g)c)\cdot h_i)$, and similarly for $F_Q(\rho,c\cdot h_i)$. Thus $\ell_{Q,A}(c\cdot h_i)$ is invariant under $c\mapsto D^\lambda(g)c$, where $D^\lambda(g)\in O(d_\lambda)$ by the orthonormality of $\{h_i^\mu\}$. Its associated real symmetric matrix therefore commutes with $D^\lambda(g)$, rendering each of its eigenspaces $G$-invariant; irreducibility of $D^\lambda$ then forces $\ell_{Q,A}(c\cdot h_i)\propto |c|^2$, proving Eq.~\eqref{eq:EM_iso}.

We now apply our framework to the multiplet $\lambda$. Since averaging Eq.~\eqref{eq:EM_multiplet} over $G$ gives $P(c\cdot h_i)P=0$, our main-text derivation of the bounds between the QFI loss and the local fidelity correlator for Abelian symmetries carries over directly to every $c\cdot h_i$. Together with Eq.~\eqref{eq:EM_iso}, we thus have $f_A(c\cdot h_i)^2\le\ell_{\lambda,A}\le f_A(c\cdot h_i)$ for every unit vector $c$, and hence
\begin{equation}
  \big(f_A^\lambda\big)^2\le\ell_{\lambda,A}\le f_A^\lambda .
  \label{eq:EM_bounds}
\end{equation}
Consequently, for the multiplet $\lambda$, the QFI loss $\ell_{Q,A}(h_i^\mu)$ of any single probe $h_i^\mu$ serves as a local SWSSB diagnostic equivalent to the maximized local fidelity correlator $f_A^\lambda$, without requiring any maximization. The same conclusion extends to single-site erasure for diagnosing global SWSSB: the state retained after erasing a single site is again weakly symmetric, so the single-site loss is isotropic within each multiplet, and the bounds between the single-site loss and the two-point fidelity correlator in the main text hold for every component, so that the single-site loss of any component likewise diagnoses global SWSSB in $\lambda$.

%isotropy holds exactly when tracing out a distant site, and since strong symmetry reduces each single-component two-point fidelity correlator to the singlet-contracted correlator of the multiplet~\cite{divi2026local}, our Abelian single-site derivation carries over directly to any individual component.

%The same applies to single-site erasure: the state retained after erasing a single site is again weakly symmetric, so the single-site loss is isotropic within each multiplet, and the bounds between the single-site loss and the two-point fidelity correlator in the main text hold for every component, so that the single-site loss of any component likewise diagnoses global SWSSB in $\lambda$.

%\CL{we can delete this part or keep just few sentences}
{\it Multiparameter estimation.}---Our framework also extends to multiparameter estimation. Taking a Hilbert--Schmidt orthonormal basis $\{h_i^k\}_{k=1}^K$ of all charged Hermitian operators at site $i$, we encode $K$ parameters into $\rho$ through an arbitrary charged rotation $e^{-i\sum_k\theta_k h_i^k}\rho\, e^{i\sum_k\theta_k h_i^k}$. At $\theta=0$, the estimation precision is governed via the multiparameter Cram\'er--Rao bound~\cite{liu2020quantum} by the symmetric logarithmic derivative QFI matrix $F(\rho)$, the real symmetric matrix uniquely determined from Eq.~\eqref{eq:QFI} by $c^T F(\rho)c=F_Q(\rho,c\cdot h_i)$ for all $c\in\mathbb{R}^K$. Erasing $B=\bar{A}$ reduces $F(\rho)$ to $F(\sigma_A)$, defining the loss matrix $L_A=\frac{1}{4}[F(\rho)-F(\sigma_A)]\succeq 0$, whose diagonal entries are the single-parameter losses of the basis operators, $(L_A)_{kk}=\ell_{Q,A}(h_i^k)$. We define the multiparameter QFI loss as its trace,
%{\it Multiparameter estimation.}---Our framework also extends to multiparameter estimation. We take a Hilbert--Schmidt orthonormal basis $\{h_i^k\}_{k=1}^K$ of all charged Hermitian operators at site $i$ and encode $K$ parameters through an arbitrary charged rotation $e^{-i\sum_k\theta_kh_i^k}$. %, an arbitrary charged rotation of site $i$. 
%The precision is then limited by the QFI matrix $F(\tau)$ at $\theta=0$, the polarization of Eq.~\eqref{eq:QFI}, through the multiparameter Cram\'er--Rao bound~\cite{}. Erasing $B$ reduces it by the loss matrix $L_A=\frac14[F(\rho)-F(\sigma_A)]$, whose diagonal entries are the single-parameter losses of the basis operators, $(L_A)_{kk}=\ell_{Q,A}(h_i^k)$. We define the multiparameter QFI loss as its trace,
\begin{equation}
  \ell^{\rm tot}_{Q,A}=\mathrm{Tr}\,L_A=\sum_{k=1}^K\ell_{Q,A}(h_i^k).
  \label{eq:EM_mploss}
\end{equation}
Although the optimal measurements for different parameters are in general incompatible, so that the multiparameter bound need not be attained jointly~\cite{liu2020quantum}, each diagonal entry of $F$ is attainable when its parameter is estimated alone; $\ell^{\rm tot}_{Q,A}$ is thus a sum of attainable single-parameter sensitivity losses.
%Although the optimal measurements for different parameters are in general incompatible, so that the multiparameter bound need not be attained jointly~\cite{Liu2020QFIM}, each diagonal entry is attained when its parameter is estimated alone; $\ell^{\rm tot}_{Q,A}$ is thus a sum of attainable single-parameter losses.

Since the trace is basis independent, we may evaluate it in a multiplet basis, where Eq.~\eqref{eq:EM_iso} gives $\ell^{\rm tot}_{Q,A}=\sum_\lambda d_\lambda\ell_{\lambda,A}$ summed over all multiplets at site $i$. By Eq.~\eqref{eq:EM_bounds}, $\ell^{\rm tot}_{Q,A}$ thus remains nonzero as $A$ grows if and only if $f_A^\lambda$ does for some multiplet, so the multiparameter QFI loss detects local SWSSB in any multiplet at site $i$. %, without decomposing the charged operators into multiplets or maximizing over them. 
Likewise, under single-site erasure of a distant site, $\ell^{\rm tot}_{Q,\bar j}$ detects global SWSSB in any multiplet. Operationally, since averaging $c^T L_A c$ uniformly over $|c|=1$ gives $\ell^{\rm tot}_{Q,A}/K$, this ratio equals the single-parameter QFI loss averaged over random rotation axes $c\cdot h_i$ on the unit sphere of charged operators. Local SWSSB in any multiplet thus renders the sensitivity to an infinitesimal random local charged rotation at site $i$ irreducibly nonlocal on average, leaving a finite part irretrievable within any bounded region $A$.

\end{document}

\title{Supplemental Material for ``Metrological Characterization of Strong-to-Weak Spontaneous Symmetry Breaking''}

\author{Chang Liu}
\altaffiliation{\href{mailto:changliu@nus.edu.sg}{changliu@nus.edu.sg}}
\affiliation{Department of Physics, National University of Singapore, Singapore 117551}
\affiliation{Centre for Quantum Technologies, National University of Singapore, Singapore 117543}

\author{Wen Wei Ho}
\altaffiliation{\href{mailto:wenweiho@nus.edu.sg}{wenweiho@nus.edu.sg}}
\affiliation{Department of Physics, National University of Singapore, Singapore 117551}
\affiliation{Centre for Quantum Technologies, National University of Singapore, Singapore 117543}

\date{\today}
\maketitle

\setcounter{equation}{0}
\setcounter{figure}{0}
\setcounter{table}{0}

In this Supplemental Material, we present the analytical derivations, proofs, and numerical procedures supporting the results in the main text. Section~\ref{sec:local_examples} discusses the three examples of exterior quantum Fisher information (QFI) loss and local strong-to-weak spontaneous symmetry breaking (SWSSB) in the main text: fermionic Gaussian states, thermal eigenstates, and the two-dimensional decohered Ising model. Section~\ref{sec:single_bound} proves the two-sided bound between the single-site QFI loss and the two-point fidelity correlator, and Sec.~\ref{sec:single_examples} examines examples of single-site erasure loss and global SWSSB. Finally, Sec.~\ref{sec:physical_meaning} shows that the QFI loss can be interpreted as the classical fluctuation of the probe operator, and how the charge of the erased region restores the global QFI.

\section{Examples of Exterior QFI Loss and Local SWSSB}
\label{sec:local_examples}
Throughout this section, we follow the setup introduced in the main text: for a strongly symmetric global state $\rho$ of $N$ qubits (or $N$ fermionic modes), a parameter $\theta$ is encoded at site $i$ by the unitary transformation $e^{-i\theta h_i}\rho\, e^{i\theta h_i}$ with a local charged Hermitian probe $h_i$, and the readout is restricted to a finite region $A \ni i$ while its exterior $B$ is traced out. Local SWSSB is diagnosed by first taking the thermodynamic limit $N \to \infty$ at fixed $A$, and then enlarging $A$ around $i$ ($R \to \infty$, where $R$ denotes the radius of $A$).

\subsection{Gaussian fermions}
\label{sec:gauss}

We consider strongly symmetric fermionic Gaussian states on $N$ modes with $\mathrm{U}(1)$ symmetry generated by the total particle number $\hat{N} = \sum_{j=1}^N c_j^\dagger c_j$. A particle-number-conserving Gaussian state $\rho$ is completely determined by its single-particle correlation matrix $C_{jk} = \mathrm{Tr}(\rho\, c_j^\dagger c_k)$. Strong $\mathrm{U}(1)$ symmetry, $e^{i\phi\hat{N}}\rho = e^{i\phi m}\rho$, confines $\rho$ to a sector of fixed particle number $m$, so its particle-number variance $\mathrm{Var}_\rho(\hat{N}) = \mathrm{Tr}[C(I - C)]$ vanishes; this forces every eigenvalue of $C$ to be $0$ or $1$, meaning that $\rho$ is a pure Slater determinant with $C^2 = C$. Tracing out the exterior modes $B$ yields a particle-number-conserving Gaussian reduced state $\sigma_A$ on $A$, characterized by the principal submatrix $C_A = C|_{A \times A}$~\cite{peschel2003calculation}.

We take the local probe to be $h_i = c_i + c_i^\dagger$, which is odd under total fermion parity $(-1)^{\hat{N}}$, so fermion-parity superselection forbids implementing the unitary rotation $e^{-i\theta h_i}$ in isolation. Physically, this probe is realized by introducing an ancillary fermionic reference mode $r$ prepared in the maximally mixed state $I_r / 2$ (retained alongside $A$) and encoding $\theta$ through the parity-even Hermitian generator
\begin{equation}
  G_i = i\gamma_r h_i, \qquad \gamma_r = r + r^\dagger,
  \label{eq:S_parity_gen}
\end{equation}
which satisfies $G_i^2 = I$ and generates the physical Gaussian unitary $e^{-i\theta G_i}$. Since $G_i$ is parity-even and supported strictly on $A \cup \{r\}$, tracing out $B$ commutes with $e^{-i\theta G_i}$; moreover, the reduced state of $r$ remains independent of $\theta$, so the reference mode alone carries no information about $\theta$. Crucially, this physical realization leaves the QFI unchanged: for any parity-even state $\tau$ on a set of modes containing $i$, %(in particular, $\tau = \rho$ and $\tau = \sigma_A$),
\begin{equation}
  F_Q\!\left(\tau \otimes \frac{I_r}{2},\, G_i\right) = F_Q(\tau, h_i).
  \label{eq:S_parity_QFI}
\end{equation}
To see this, we consider the eigendecomposition $\tau = \sum_m p_m |m\rangle\langle m|$ of definite fermion parity. %Ordering mode $r$ after the system modes in the product Fock basis $|m, \nu_r\rangle = |m\rangle|\nu_r\rangle$ ($\nu_r \in \{0, 1\}$), 
Then $\tau \otimes (I_r / 2)$ has the eigendecomposition $\tau \otimes (I_r / 2) = \sum_{m,\nu_r} p_{m,\nu_r} |m, \nu_r\rangle\langle m, \nu_r|$ ($\nu_r \in \{0, 1\}$) with eigenvalues $p_{m,\nu_r} = p_m / 2$. Using the spectral representation of the QFI in Eq.~\eqref{M-eq:QFI} of the main text, we thus obtain
\begin{equation*}
  \begin{aligned}
    F_Q\!\left(\tau \otimes \frac{I_r}{2},\, G_i\right)
    &= 2 \sum_{\nu_r, \nu_r' \in \{0,1\}} \sum_{m,n:\, p_m + p_n > 0} \frac{(p_{m,\nu_r} - p_{n,\nu_r'})^2}{p_{m,\nu_r} + p_{n,\nu_r'}}\, \big|\langle m, \nu_r | G_i | n, \nu_r' \rangle\big|^2 \\
    &= 2 \sum_{\nu_r \in \{0,1\}} \frac{1}{2} \sum_{m,n:\, p_m + p_n > 0} \frac{(p_m - p_n)^2}{p_m + p_n}\, \big|\langle m | h_i | n \rangle\big|^2 = F_Q(\tau, h_i),
  \end{aligned}
\end{equation*}
where the second equality uses $|\langle m, \nu_r | G_i | n, \nu_r' \rangle|^2 = \delta_{\nu_r,\, 1 - \nu_r'}\, |\langle m | h_i | n \rangle|^2$, since $G_i = i\gamma_r h_i$ flips $\nu_r \mapsto 1 - \nu_r$. Therefore, both the global and subsystem QFIs as well as $\ell_{Q,A}(h_i)$ are unaffected and can be computed directly using $h_i$.
% and the Jordan--Wigner parity sign drops out of the squared modulus. Both the global and subsystem QFIs---and hence $\ell_{Q,A}(h_i)$---are therefore unaffected and can be computed directly using $h_i$.

\subsubsection{QFI loss of Gaussian fermions}
\label{sec:gauss_qfi}

We now derive the exact expression for the exterior QFI loss of $\mathrm{U}(1)$ strongly symmetric Gaussian fermions. Since $h_i^2 = I$, Eq.~\eqref{M-eq:baseline} of the main text gives the global QFI $F_Q(\rho, h_i) = 4\,\mathrm{Tr}(\rho h_i^2) = 4$. To evaluate $F_Q(\sigma_A, h_i)$, we diagonalize $\sigma_A$ into independent eigenmodes,
\begin{equation}
  \sigma_A = \bigotimes_\alpha \big[(1 - \lambda_\alpha)|0_\alpha\rangle\langle 0_\alpha| + \lambda_\alpha |1_\alpha\rangle\langle 1_\alpha|\big],
  \label{eq:S_sigmaA_modes}
\end{equation}
where $d_\alpha = \sum_{j \in A} \phi_\alpha(j) c_j$ denotes the annihilation operator of eigenmode $\alpha$ of $\sigma_A$, and $\lambda_\alpha $ is the occupation number of mode $\alpha$, equal to the eigenvalue of $C_A$ with normalized eigenvector $\phi_\alpha$ [$(C_A)_{jk} = \sum_\alpha \lambda_\alpha \phi_\alpha(j)\phi_\alpha^*(k)$].

We then write the charged probe in this eigenmode basis as $h_i = \sum_\alpha [\phi_\alpha^*(i) d_\alpha + \phi_\alpha(i) d_\alpha^\dagger]$. Using the spectral representation of the QFI, we obtain
\begin{equation}
  \begin{aligned}
    F_Q(\sigma_A, h_i)
    &= 2 \sum_{\bm{n}, \bm{n}':\, p_{\bm{n}} + p_{\bm{n}'} > 0} \frac{(p_{\bm{n}} - p_{\bm{n}'})^2}{p_{\bm{n}} + p_{\bm{n}'}}\, \big|\langle \bm{n} | h_i | \bm{n}' \rangle\big|^2 \\
    &= 4 \sum_\alpha |\phi_\alpha(i)|^2 \sum_{\bm{n}_{\setminus\alpha}} p_{\bm{n}_{\setminus\alpha}}\, \frac{[(1 - \lambda_\alpha) - \lambda_\alpha]^2}{(1 - \lambda_\alpha) + \lambda_\alpha} \\
    &= 4 \sum_\alpha (1 - 2\lambda_\alpha)^2 |\phi_\alpha(i)|^2 = 4\big[(I - 2C_A)^2\big]_{ii},
  \end{aligned}
  \label{eq:S_gauss_FQ}
\end{equation}
where $|\bm{n}\rangle = \bigotimes_\beta |n_\beta\rangle$ ($n_\beta \in \{0, 1\}$) are the occupation eigenstates of $\sigma_A$ with eigenvalues $p_{\bm{n}}$, and the second equality uses that $h_i$ connects only configurations differing in a single mode $\alpha$, whose weights $p_{\bm{n}_{\setminus\alpha}}(1 - \lambda_\alpha)$ and $p_{\bm{n}_{\setminus\alpha}}\lambda_\alpha$ share the joint probability $p_{\bm{n}_{\setminus\alpha}}$ of the remaining modes ($\sum_{\bm{n}_{\setminus\alpha}} p_{\bm{n}_{\setminus\alpha}} = 1$). We then obtain the exact expression for the QFI loss of Gaussian fermions,
\begin{equation}
  \ell_{Q,A}(h_i) = 1 - \big[(I - 2C_A)^2\big]_{ii} = 4\big[C_A(I - C_A)\big]_{ii} = 4\bigg(C_{ii} - \sum_{j \in A} |C_{ij}|^2\bigg) = 4 \sum_{j \in B} |C_{ij}|^2,
  \label{eq:S_gauss_loss}
\end{equation}
where the last equality uses $C^2 = C$, which gives $C_{ii} = \sum_{j=1}^N |C_{ij}|^2$.

We next prove that $\ell_{Q,A}(h_i) = f_A(h_i)^2$, saturating the lower bound between the QFI loss and the local fidelity correlator in Eq.~\eqref{M-eq:bounds} of the main text. Writing $\phi_\alpha(i) = |\phi_\alpha(i)| e^{i\vartheta_\alpha}$, we express the probe as $h_i = \sum_\alpha |\phi_\alpha(i)| \gamma_\alpha$ in terms of the Majorana fermion modes $\gamma_\alpha = e^{-i\vartheta_\alpha} d_\alpha + e^{i\vartheta_\alpha} d_\alpha^\dagger$, which satisfy $\{\gamma_\alpha, \gamma_\beta\} = 2\delta_{\alpha\beta}$. When $\ell_{Q,A}(h_i) = 0$, Eq.~\eqref{M-eq:bounds} immediately implies $f_A(h_i) = 0$. For $\ell_{Q,A}(h_i) > 0$, we define
\begin{equation}
  V = \frac{1}{\sqrt{\ell_{Q,A}(h_i)}} \sum_\alpha w_\alpha \gamma_\alpha, \qquad w_\alpha = 2\sqrt{\lambda_\alpha(1 - \lambda_\alpha)}\, |\phi_\alpha(i)|.
  \label{eq:S_gauss_V}
\end{equation}
Since $\{\gamma_\alpha, \gamma_\beta\} = 2\delta_{\alpha\beta}$ and $\sum_\alpha w_\alpha^2 = 4\sum_\alpha \lambda_\alpha(1 - \lambda_\alpha)|\phi_\alpha(i)|^2 = \ell_{Q,A}(h_i)$, the operator $V$ is Hermitian and unitary ($V^2 = I$). Evaluating $\mathrm{Tr}(\sqrt{\sigma_A}\, h_i \sqrt{\sigma_A}\, V)$ in the occupation eigenbasis $\{|\bm{n}\rangle\}$ of $\sigma_A$ and using trace-norm duality, we obtain
\begin{equation}
  \begin{aligned}
    f_A(h_i) = \big\|\sqrt{\sigma_A}\, h_i \sqrt{\sigma_A}\big\|_1
    &\ge \mathrm{Tr}\big(\sqrt{\sigma_A}\, h_i \sqrt{\sigma_A}\, V\big)
    = \sum_{\bm{n}, \bm{n}'} \sqrt{p_{\bm{n}} p_{\bm{n}'}}\, \langle \bm{n} | h_i | \bm{n}' \rangle \langle \bm{n}' | V | \bm{n} \rangle \\
    &= \frac{2}{\sqrt{\ell_{Q,A}(h_i)}} \sum_\alpha \sqrt{\lambda_\alpha(1 - \lambda_\alpha)}\, |\phi_\alpha(i)|\, w_\alpha \sum_{\bm{n}_{\setminus\alpha}} p_{\bm{n}_{\setminus\alpha}}
    = \sqrt{\ell_{Q,A}(h_i)},
  \end{aligned}
  \label{eq:S_gauss_equality}
\end{equation}
where the second line uses $|\langle \bm{n} | \gamma_\alpha | \bm{n}' \rangle|^2 = 1$ for configurations differing solely in mode $\alpha$ and $\sum_{\bm{n}_{\setminus\alpha}} p_{\bm{n}_{\setminus\alpha}} = 1$. Together with $f_A(h_i)^2 \le \ell_{Q,A}(h_i)$ from Eq.~\eqref{M-eq:bounds} of the main text, this establishes $\ell_{Q,A}(h_i) = f_A(h_i)^2$ for every $\mathrm{U}(1)$ strongly symmetric fermionic Gaussian state.

\subsubsection{Ground state of a random quadratic Hamiltonian}
\label{sec:gauss_goe}

We first consider the $m$-particle ground state ($\nu = m/N$) of the random quadratic Hamiltonian $\mathcal{H} = \sum_{j,k=1}^N J_{jk} c_j^\dagger c_k$, where $J$ is drawn from the Gaussian orthogonal ensemble (GOE)~\cite{divi2026local}. By the orthogonal invariance of the GOE, the matrix $O \in O(N)$ of single-particle eigenvectors of $J$ is Haar-distributed on $O(N)$, and $C_{ij} = \sum_{k=1}^m O_{ik} O_{jk}$. For $i \neq j$, orthogonal Weingarten calculus~\cite{collins2006integration} gives $\mathbb{E}[O_{ik}^2 O_{jk}^2] = 1 / [N(N + 2)]$ and $\mathbb{E}[O_{ik} O_{jk} O_{il} O_{jl}] = -1 / [N(N - 1)(N + 2)]$ ($k \neq l$), from which $\mathbb{E}[C_{ij}^2] = m(N - m) / [N(N - 1)(N + 2)]$. Summing over the $N - |A|$ exterior modes in Eq.~\eqref{eq:S_gauss_loss} yields the exact finite-$N$ ensemble average,
\begin{equation}
  \mathbb{E}\big[\ell_{Q,A}(h_i)\big] = 4\nu(1 - \nu)\!\left(1 - \frac{|A|}{N}\right)\frac{N^2}{(N - 1)(N + 2)},
  \label{eq:S_goe_mean}
\end{equation}
which converges to $4\nu(1 - \nu)$ as $N \to \infty$ for any fixed finite region $A$. Since $\lim_{R\to\infty}\lim_{N\to\infty} \ell_{Q,A}(h_i) = 4\nu(1 - \nu) > 0$ for $0 < \nu < 1$ while $|C_{ij}| = O(N^{-1/2})$ vanishes at finite separation, this pure state exhibits local SWSSB. %In Fig.~\ref{M-fig:examples}(a) of the main text, we simulate $N = 256$, $1024$, and $4096$ at filling $\nu = 1/4$ ($m = N/4$) for windows of $|A| = 2R + 1$ modes by generating $J = (X + X^T)/\sqrt{2}$ from real standard normal matrices $X$, diagonalizing $J$ exactly, and averaging Eq.~\eqref{eq:S_gauss_loss} over all $N$ probe sites and over $400$, $40$, and $6$ disorder realizations, respectively.

\subsubsection{Ground state of the one-dimensional free Fermi gas}
\label{sec:gauss_1d}

We next consider the ground state of the one-dimensional tight-binding chain $\mathcal{H} = -\sum_j (c_j^\dagger c_{j+1} + \mathrm{H.c.})$ in the thermodynamic limit at filling $\nu \in (0, 1)$, which fills the Fermi sea $|k| \le k_F = \pi\nu$ and yields the off-diagonal correlation matrix elements $C_{ij} = \int_{-k_F}^{k_F} \frac{dk}{2\pi}\, e^{ik(j - i)} = \sin(k_F r)/(\pi r)$ for $r = |i - j| \ge 1$. Taking $A = \{i - R, \dots, i + R\}$ to be a window of radius $R$ centered at $i$, both sides $|j - i| > R$ contribute equally to Eq.~\eqref{eq:S_gauss_loss}, yielding
\begin{equation}
  \ell_{Q,A}(h_i) = \frac{8}{\pi^2} \sum_{r = R + 1}^\infty \frac{\sin^2(k_F r)}{r^2}
  = \frac{4}{\pi^2} \sum_{r = R + 1}^\infty \frac{1}{r^2} - \frac{4}{\pi^2} \sum_{r = R + 1}^\infty \frac{\cos(2k_F r)}{r^2}
  = \frac{4}{\pi^2 R} + O(R^{-2}).
  \label{eq:S_fermi_1d}
\end{equation}
Here the first sum evaluates to $R^{-1} + O(R^{-2})$ by integral comparison, while for $0 < k_F < \pi$ the partial sums $\sum_{r=1}^n \cos(2k_F r)$ are uniformly bounded in $n$ by $1 / |\sin k_F|$, so summation by parts bounds the oscillatory sum by $O(R^{-2})$. The leading $4/(\pi^2 R)$ decay is independent of filling for $0 < \nu < 1$ and vanishes as $R \to \infty$, confirming the absence of local SWSSB. From Eq.~\eqref{eq:S_gauss_equality}, the local fidelity correlator vanishes with a distinct power law, $f_A(h_i) = \sqrt{\ell_{Q,A}(h_i)} = 2 / (\pi \sqrt{R}) + O(R^{-3/2})$, whereas the local R\'enyi-1 correlator decays as $R^{-1}$~\cite{divi2026local}. %In Fig.~\ref{M-fig:examples}(a) of the main text, we evaluate Eq.~\eqref{eq:S_gauss_loss} on finite chains of sizes $N = 256$, $1024$, and $4096$ at filling $\nu = 1/4$; since $m = N/4$ is even, we impose antiperiodic boundary conditions ($c_{N+1} = -c_1$) to obtain a nondegenerate closed-shell ground state, for which $|C_{ij}| = |\sin(\pi m r / N)| / [N \sin(\pi r / N)]$ ($1 \le r \le N/2$) approaches $|\sin(k_F r)| / (\pi r)$ for $r \ll N$.

\subsection{Thermal eigenstates}
\label{sec:thermal}

We consider a strongly symmetric finite-energy-density eigenstate $|\psi\rangle$ of a symmetric local Hamiltonian $\mathcal{H}$ in a fixed symmetry sector, and let $\gamma = e^{-\beta \mathcal{K}} / \mathrm{Tr}\,e^{-\beta \mathcal{K}}$ ($\mathcal{K} = \mathcal{H} - \mu \mathcal{Q}$) be the global grand-canonical Gibbs state with the same energy and charge densities (with $\mu = 0$ for discrete symmetry groups). Throughout this subsection, we work in the thermodynamic limit $N \to \infty$ at fixed finite region $A \ni i$, in which subsystem ETH~\cite{garrison2018does,dymarsky2018subsystem} ensures that the reduced state $\sigma_A$ converges to $\gamma_A \equiv \mathrm{Tr}_B\,\gamma$. %Because $\gamma_A$ has full rank, the denominators in Eq.~\eqref{M-eq:QFI} of the main text stay bounded away from zero, so $F_Q(\tau, h_i)$ is continuous at $\tau = \gamma_A$. 
Since $h_i$ acts within $A$, we have $\mathrm{Tr}(\gamma_A h_i^2) = \mathrm{Tr}(\gamma h_i^2) \equiv \langle h_i^2 \rangle_\gamma$, while the data-processing inequality for the QFI under $\mathrm{Tr}_B$ yields $F_Q(\gamma_A, h_i) \le F_Q(\gamma, h_i)$. The exterior QFI loss therefore satisfies
\begin{equation}
  \ell_{Q,A}(h_i) = \langle h_i^2 \rangle_\gamma - \frac{1}{4} F_Q(\gamma_A, h_i)
  \ge L_{\mathrm{th}} \equiv \langle h_i^2 \rangle_\gamma - \frac{1}{4} F_Q(\gamma, h_i).
  \label{eq:S_thermal_Lth}
\end{equation}
We now evaluate $L_{\mathrm{th}}$ to derive Eqs.~\eqref{M-eq:thermal_window} and~\eqref{M-eq:thermal_bound} of the main text. Writing $\gamma$ in the eigenbasis $\mathcal{K}|n\rangle = E_n|n\rangle$ with Boltzmann weights $p_n = e^{-\beta E_n} / \mathrm{Tr}\,e^{-\beta \mathcal{K}}$,  we obtain
\begin{equation}
  L_{\mathrm{th}} = \sum_{m,n} \frac{2 p_m p_n}{p_m + p_n}\, \big|\langle m | h_i | n \rangle\big|^2.
  \label{eq:S_thermal_harm}
\end{equation}
Denoting $\omega_{mn} = E_m - E_n$, we have $p_m / p_n = e^{-\beta \omega_{mn}}$, so the harmonic-mean weight factorizes as
\begin{equation}
  \frac{2 p_m p_n}{p_m + p_n}
  = \frac{p_m + p_n}{2} \left(\frac{2\sqrt{p_m p_n}}{p_m + p_n}\right)^2
  = \frac{p_m + p_n}{2}\, \mathrm{sech}^2\!\frac{\beta\omega_{mn}}{2}.
  \label{eq:S_thermal_weight}
\end{equation}
Since $\mathrm{sech}^2$ is even and $|\langle m | h_i | n \rangle| = |\langle n | h_i | m \rangle|$ for the Hermitian operator $h_i$, the $p_m$ and $p_n$ terms contribute equally to Eq.~\eqref{eq:S_thermal_harm}, yielding
\begin{equation}
  L_{\mathrm{th}} = \sum_{m,n} p_n\, \mathrm{sech}^2\!\frac{\beta(E_m - E_n)}{2}\, \big|\langle m | h_i | n \rangle\big|^2
  = \int_{-\infty}^{\infty} \frac{d\omega}{2\pi}\, S_h(\omega)\, \mathrm{sech}^2\!\frac{\beta\omega}{2},
  \label{eq:S_thermal_sech}
\end{equation}
which establishes Eq.~\eqref{M-eq:thermal_window} of the main text. Here $S_h(\omega) = \int_{-\infty}^{\infty} dt\, e^{i\omega t} \langle h_i(t) h_i \rangle_\gamma = 2\pi \sum_{m,n} p_n |\langle m | h_i | n \rangle|^2 \delta(\omega - \omega_{mn})$ is the dynamical structure factor of the probe with $h_i(t) = e^{i\mathcal{K}t} h_i e^{-i\mathcal{K}t}$. Note that the inequality~\eqref{eq:S_thermal_Lth} becomes tight as $R \to \infty$ whenever $F_Q(\gamma_A, h_i) \to F_Q(\gamma, h_i)$, as expected when $\gamma$ has a finite correlation length so that the optimal measurement for $\gamma$ can be approximated quasilocally around $i$~\cite{MengShi2026}.

To obtain the explicit lower bound in Eq.~\eqref{M-eq:thermal_bound} of the main text, we %assume $\langle h_i^2 \rangle_\gamma > 0$ (otherwise the bound is trivial) and 
define the transition-frequency distribution
\begin{equation}
  q(\omega) = \frac{1}{\langle h_i^2 \rangle_\gamma} \sum_{m,n} p_n\, \big|\langle m | h_i | n \rangle\big|^2\, \delta(\omega - \omega_{mn}),
  \label{eq:S_thermal_q}
\end{equation}
which is nonnegative and normalized since $\sum_{m,n} p_n |\langle m | h_i | n \rangle|^2 = \mathrm{Tr}(\gamma h_i^2) = \langle h_i^2 \rangle_\gamma$. Because $\mathrm{sech}^2(\beta\omega/2)$ is even in $\omega$, Eq.~\eqref{eq:S_thermal_sech} can be written as
\begin{equation}
  L_{\mathrm{th}} = \langle h_i^2 \rangle_\gamma\, \mathbb{E}_q\big[\varphi(\omega^2)\big], \qquad \varphi(x) = \mathrm{sech}^2\!\left(\frac{\beta\sqrt{x}}{2}\right) \quad (x \ge 0).
  \label{eq:S_thermal_phi}
\end{equation}
We next show that $\varphi(x)$ is convex for $x \ge 0$. Setting $y = |\beta|\sqrt{x}/2 > 0$, direct differentiation gives
\begin{equation}
  \varphi''(x) = \frac{\beta^2\,\mathrm{sech}^4 y}{16xy}\big[\sinh(2y) - 2y + 4y\sinh^2 y\big] \ge 0,
  \label{eq:S_thermal_convex}
\end{equation}
since $\sinh(2y) \ge 2y$ for $y \ge 0$. Jensen's inequality therefore yields $\mathbb{E}_q[\varphi(\omega^2)] \ge \varphi(\mathbb{E}_q[\omega^2])$.
Finally, using $\omega_{mn} \langle m | h_i | n \rangle = \langle m | [\mathcal{K}, h_i] | n \rangle$ and defining the Hermitian operator $\dot{h}_i = i[\mathcal{K}, h_i]$, we evaluate the second moment as
\begin{equation}
  \mathbb{E}_q[\omega^2] = \frac{1}{\langle h_i^2 \rangle_\gamma} \sum_{m,n} p_n\, \big|\langle m | \dot{h}_i | n \rangle\big|^2 = \frac{\langle \dot{h}_i^{\,2} \rangle_\gamma}{\langle h_i^2 \rangle_\gamma} \equiv \bar{\omega}_i^2.
  \label{eq:S_thermal_omega2}
\end{equation}
Combining Eqs.~\eqref{eq:S_thermal_Lth}, \eqref{eq:S_thermal_phi}, and~\eqref{eq:S_thermal_omega2} yields
\begin{equation}
  \ell_{Q,A}(h_i) \ge \langle h_i^2 \rangle_\gamma\, \mathrm{sech}^2\!\frac{\beta\bar{\omega}_i}{2},
  \label{eq:S_thermal_bound}
\end{equation}
which is Eq.~\eqref{M-eq:thermal_bound} of the main text. Because $\mathcal{K} = \mathcal{H} - \mu \mathcal{Q}$ is a sum of local terms, $\dot{h}_i = i[\mathcal{K}, h_i]$ is strictly local around $i$; hence in the thermodynamic limit both $\langle h_i^2 \rangle_\gamma$ and $\langle \dot{h}_i^{\,2} \rangle_\gamma$ coincide with their expectation values in $|\psi\rangle$, and the lower bound~\eqref{eq:S_thermal_bound} remains strictly positive at any finite temperature whenever $\langle h_i^2 \rangle_\gamma > 0$. Finally, we emphasize that the lower bounds~\eqref{eq:S_thermal_Lth} and~\eqref{eq:S_thermal_bound} rely on the convergence $\sigma_A \to \gamma_A$ and therefore hold in the thermodynamic limit $N \to \infty$ at fixed $A$; at finite system size $N$, finite-size deviations of $\sigma_A$ from $\gamma_A$ can cause $\ell_{Q,A}(h_i)$ to fall below these bounds.

%The same derivation applies directly to the strongly symmetric canonical Gibbs state $\rho_\beta = P e^{-\beta H} P / \mathrm{Tr}(P e^{-\beta H})$, where $P$ projects onto a fixed symmetry sector. By the local equivalence of ensembles~\cite{brandao2015equivalence,tasaki2018local}, its reduced state $\sigma_A = \mathrm{Tr}_B\,\rho_\beta$ on any fixed finite region $A \ni i$ converges in the thermodynamic limit $N \to \infty$ to the same grand-canonical marginal $\gamma_A$. Because $\rho_\beta$ is strongly symmetric, Eq.~\eqref{M-eq:loss_retained} of the main text again applies, so the thermodynamic-limit lower bounds in Eqs.~\eqref{M-eq:thermal_window} and~\eqref{M-eq:thermal_bound} of the main text hold identically for $\rho_\beta$, establishing local SWSSB at finite temperature in the absence of conventional symmetry breaking.

\subsubsection{Numerical verification in the $J_1$-$J_2$ XXZ chain}
\label{sec:thermal_xxz}

To illustrate our thermal-eigenstate bounds, we numerically compute the exterior QFI loss for eigenstates of the nonintegrable $J_1$-$J_2$ XXZ spin-$1/2$ chain~\cite{SantosRigol2010,TorresHerrera2014} with periodic boundary conditions,
\begin{equation}
  \mathcal{H} = \sum_{i=1}^{N}\sum_{n=1,2} J_n \big(X_i X_{i+n} + Y_i Y_{i+n} + \Delta\, Z_i Z_{i+n}\big),
  \label{eq:S_xxz}
\end{equation}
where $X_i, Y_i, Z_i$ denote Pauli matrices.
The Hamiltonian conserves the total magnetization $S^z = \frac{1}{2}\sum_{i=1}^N Z_i$, generating an on-site $\mathrm{U}(1)$ symmetry. We work in the charge sector $S^z = 0$ and take the local charged probe $h_i = X_i$. Since $X_i^2 = I$, we have $\langle X_i^2 \rangle_\gamma = 1$ and $F_Q(\rho, X_i) = 4$. Moreover, $\mathcal{H}$ is invariant under the global spin flip $\prod_{i=1}^N X_i$, which maps $S^z \mapsto -S^z$; the $S^z = 0$ sector therefore corresponds to zero chemical potential, so $\mathcal{K} = \mathcal{H}$ and the grand-canonical Gibbs state is $\gamma = e^{-\beta \mathcal{H}}/\mathrm{Tr}\,e^{-\beta \mathcal{H}}$.

\begin{figure}[t]
  \centering
  \includegraphics[width=0.95\textwidth]{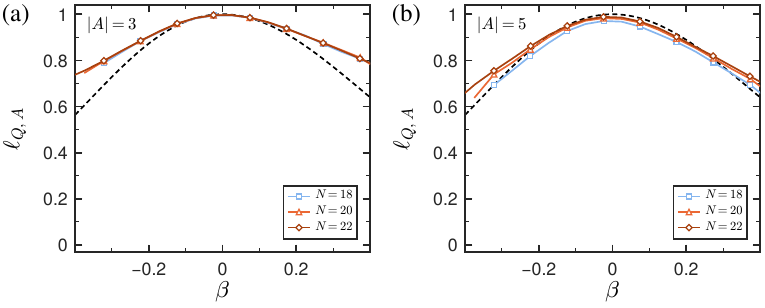}
  \caption{Finite-size convergence of the exterior QFI loss $\ell_{Q,A}(X_i)$ for eigenstates of the $J_1$-$J_2$ XXZ chain~\eqref{eq:S_xxz} with $J_1=1$ and $J_2=\Delta=1/2$ in the $S^z=0$, $k=0$ sector, versus the inverse temperature $\beta$, for different chain lengths $N$: (a)~$|A|=3$ and (b)~$|A|=5$, with $A$ centered on $i$. Solid lines show averages over eigenstates in $\beta$-bins of width $0.05$, and the dashed line marks the thermodynamic-limit lower bound~\eqref{eq:S_thermal_bound}. As $N$ increases at fixed $|A|$, the finite-size dip below the bound near $\beta=0$ shrinks.
  }
  \label{fig:thermal_xxz}
\end{figure}

For each eigenstate $|\psi\rangle$ of energy $E = \langle\psi|\mathcal{H}|\psi\rangle$, we assign an effective inverse temperature $\beta$ by matching $E = \mathrm{Tr}(\mathcal{H} e^{-\beta \mathcal{H}})/\mathrm{Tr}\,e^{-\beta \mathcal{H}}$. %The thermodynamic-limit lower bound~\eqref{eq:S_thermal_bound} then reads $\mathrm{sech}^2(\beta\bar{\omega}_i/2)$, where $\bar{\omega}_i^2 = \langle\dot{h}_i^{\,2}\rangle_\gamma$ and $\dot{h}_i = i[H, X_i]$ is a local operator supported on the five sites $\{i-2, \dots, i+2\}$. 
For the numerical results in Fig.~\ref{M-fig:examples}(b) of the main text (as well as Fig.~\ref{fig:thermal_xxz}), we set $J_1 = 1$ and $J_2 = \Delta = 1/2$. Specifically, in Fig.~\ref{M-fig:examples}(b) we perform exact diagonalization in the $S^z = 0$, zero-momentum ($k = 0$) sector at $N = 22$ and average $\ell_{Q,A}(X_i)$ over eigenstates in $\beta$-bins of width $0.05$ for contiguous subsystems of sizes $|A| = 1, 3, 5$ centered on $i$. For $|A| = 1$, $\mathrm{U}(1)$ symmetry enforces $\langle X_i \rangle = \langle Y_i \rangle = 0$ while translation invariance in the $S^z = 0$ sector enforces $\langle Z_i \rangle = 0$, yielding $\sigma_A = I/2$ and hence $\ell_{Q,A}(X_i) = 1$ identically across all eigenstates in this sector.

To verify convergence to the thermodynamic limit, Fig.~\ref{fig:thermal_xxz} shows the bin-averaged $\ell_{Q,A}(X_i)$ for increasing system sizes $N$ at fixed subsystem sizes $|A| = 3$ and $|A| = 5$. As $N$ grows, the curves shift upward near $\beta = 0$ and the finite-size dip below Eq.~\eqref{eq:S_thermal_bound} systematically diminishes, exhibiting a clear trend toward restoring the bound in the thermodynamic limit as $\sigma_A \to \gamma_A$.

\subsection{Two-dimensional decohered Ising model}
\label{sec:ising}

We consider the two-dimensional $\mathbb{Z}_2$ decohered Ising state $\rho_p = \prod_{\langle jk \rangle} \mathcal{E}_{jk}[\rho_0]$ on the square lattice, where $\rho_0 = \bigotimes_j |+\rangle\langle +|_j$ and $\mathcal{E}_{jk}[\rho] = (1 - p)\rho + p Z_j Z_k \rho Z_k Z_j$ ($0 \le p \le 1/2$) acts on every nearest-neighbor bond. The state $\rho_p$ is strongly symmetric under $\prod_j X_j$, so for the local charged probe $h_i = Z_i$ its global QFI is $F_Q(\rho_p, Z_i) = 4$.

We first show that the reduced state $\sigma_A = \mathrm{Tr}_B\,\rho_p$ of any finite region $A \ni i$ can be obtained exactly in the thermodynamic limit, because all bond decoherence channels $\mathcal{E}_{jk}$ mutually commute. For any bond contained in the exterior $B$ ($j, k \in B$), cyclicity of the partial trace gives $\mathrm{Tr}_B(Z_j Z_k \tau Z_k Z_j) = \mathrm{Tr}_B\,\tau$ for any operator $\tau$, so $\mathcal{E}_{jk}$ does not affect the reduced state $\sigma_A$ on $A$. For a boundary bond crossing $\partial A$ with $j \in A$ and $k \in B$, we have $\mathrm{Tr}_B(Z_j Z_k \tau Z_k Z_j) = Z_j(\mathrm{Tr}_B\,\tau)Z_j$, so $\mathcal{E}_{jk}$ acts on $A$ as the single-site dephasing channel $\mathcal{D}_j[\sigma] = (1 - p)\sigma + p Z_j \sigma Z_j$. Since $\rho_0$ is a product state, tracing out $B$ yields the exact reduced state
\begin{equation}
  \sigma_A = \prod_{\text{cut }\langle jk\rangle,\, j\in A} \mathcal{D}_j \prod_{\langle jk\rangle \subset A} \mathcal{E}_{jk}\!\left[\bigotimes_{j\in A} |+\rangle\langle +|_j\right],
  \label{eq:S_ising_window}
\end{equation}
where $\mathcal{D}_j$ acts on each boundary site once for every cut bond attached to it. Because $\sigma_A$ depends only on the bonds touching $A$, Eq.~\eqref{eq:S_ising_window} gives the reduced state exactly in the thermodynamic limit.

%where a boundary site adjacent to multiple cut bonds (such as a corner of a square window) is acted upon by $\mathcal{D}_j$ once for each cut bond. Thus $\sigma_A$ depends only on the bonds incident on $A$, taking the thermodynamic limit exactly.

We next show that the exterior QFI loss quantifies the uncertainty in the spin at site $i$ given the surrounding $X$-basis measurement record. Specifically, it takes the form of an average conditional variance, and we also derive the corresponding expression for the local fidelity correlator.  Since every channel in Eq.~\eqref{eq:S_ising_window} maps $X$-basis projectors to mixtures of $X$-basis projectors, $\sigma_A$ is diagonal in the $X$ basis,
%We next establish Eq.~\eqref{M-eq:ising_loss} of the main text, showing that the exterior QFI loss can be interpreted as the uncertainty in the spin at site $i$ given the surrounding $X$-basis measurement record---quantified by its average conditional variance---and derive the corresponding expression for the local fidelity correlator. Every channel in Eq.~\eqref{eq:S_ising_window} maps $X$-basis projectors to mixtures of $X$-basis projectors, so $\sigma_A$ is diagonal in the $X$ basis,
\begin{equation}
  \sigma_A = \sum_{\bm{x} \in \{\pm 1\}^A} P_A(\bm{x})\, |\bm{x}\rangle\langle\bm{x}|,
  \label{eq:S_ising_diag}
\end{equation}
where $P_A(\bm{x})$ is the probability of obtaining the configuration $\bm{x}$ under the channels in Eq.~\eqref{eq:S_ising_window}: an error on an internal bond flips both of its sites, whereas an error on a cut bond flips only one site in $A$. Writing $\bm{x} = (x_i, \bm{x}_{\setminus i})$ and conditioning on the surrounding record $\bm{x}_{\setminus i} \in \{\pm 1\}^{A \setminus \{i\}}$, we rewrite $\sigma_A$ in the block-diagonal form
%where $P_A(\bm{x})$ is the probability that independent errors on the bonds incident on $A$ flip precisely the spins with $x_k = -1$ (an internal bond error flips both of its endpoints, whereas a cut bond error flips only its site in $A$). Splitting $\bm{x} = (x_i, \bm{x}_{\setminus i})$ and conditioning on the surrounding record $\bm{x}_{\setminus i} \in \{\pm 1\}^{A \setminus \{i\}}$ brings $\sigma_A$ into the block-diagonal form
\begin{equation}
  \sigma_A = \sum_{\bm{x}_{\setminus i}} P_A(\bm{x}_{\setminus i})\, |\bm{x}_{\setminus i}\rangle\langle\bm{x}_{\setminus i}| \otimes \tau_i(\bm{x}_{\setminus i}), \qquad
  \tau_i(\bm{x}_{\setminus i}) = \frac{I + m_i(\bm{x}_{\setminus i})\, X_i}{2},
  \label{eq:S_ising_cq}
\end{equation}
where $P_A(\bm{x}_{\setminus i}) = \sum_{x_i = \pm 1} P_A(x_i, \bm{x}_{\setminus i})$ is the marginal probability of $\bm{x}_{\setminus i}$ and $m_i(\bm{x}_{\setminus i}) = \mathbb{E}[x_i \mid \bm{x}_{\setminus i}]$ is the conditional expectation value of $x_i$. Because the rotation $e^{-i\theta Z_i}$ acts only on site $i$, it leaves both the orthogonal projectors $|\bm{x}_{\setminus i}\rangle\langle\bm{x}_{\setminus i}|$ and the weights $P_A(\bm{x}_{\setminus i})$ independent of $\theta$, so the QFI is the weighted average over blocks,
\begin{equation}
  F_Q(\sigma_A, Z_i) = \sum_{\bm{x}_{\setminus i}} P_A(\bm{x}_{\setminus i})\, F_Q\!\big(\tau_i(\bm{x}_{\setminus i}), Z_i\big).
  \label{eq:S_ising_FQ_blocks}
\end{equation}
In the $X$ eigenbasis, $\tau_i$ has eigenvalues $(1 \pm m_i)/2$ and $Z_i$ exchanges $|+\rangle_i$ and $|-\rangle_i$, yielding $F_Q(\tau_i, Z_i) = 4m_i^2$. Since $F_Q(\rho_p, Z_i) = 4$ and $1 - m_i^2 = \mathrm{Var}(x_i \mid \bm{x}_{\setminus i})$ for $x_i \in \{\pm 1\}$, we obtain
\begin{equation}
  \ell_{Q,A}(Z_i) = 1 - \mathbb{E}\big[m_i^2\big] = \mathbb{E}_{\bm{x}_{\setminus i}}\!\left[\mathrm{Var}(x_i \mid \bm{x}_{\setminus i})\right].
  \label{eq:S_ising_var}
\end{equation}
Similarly, $\sqrt{\sigma_A}\, Z_i \sqrt{\sigma_A}$ is block diagonal in the same basis, and in each block $\sqrt{\tau_i}\, Z_i \sqrt{\tau_i}$ has off-diagonal entries $\frac{1}{2}\sqrt{1 - m_i^2}$ in the $X$ basis, giving trace norm $\sqrt{1 - m_i^2}$. Summing over blocks yields the local fidelity correlator
\begin{equation}
  f_A(Z_i) = \big\|\sqrt{\sigma_A}\, Z_i \sqrt{\sigma_A}\big\|_1 = \mathbb{E}_{\bm{x}_{\setminus i}}\!\left[\sqrt{\mathrm{Var}(x_i \mid \bm{x}_{\setminus i})}\right].
  \label{eq:S_ising_fA}
\end{equation}

Equation~\eqref{eq:S_ising_var} equals the minimum mean-square error with which the spin $x_i$ at site $i$ can be inferred from the surrounding measurement record $\bm{x}_{\setminus i}$ in $A\setminus\{i\}$. Writing $g = \sqrt{\mathrm{Var}(x_i \mid \bm{x}_{\setminus i})} \in [0, 1]$, we have $\ell_{Q,A}(Z_i) = \mathbb{E}[g^2]$ and $f_A(Z_i) = \mathbb{E}[g]$, so the general bounds in Eq.~\eqref{M-eq:bounds} of the main text reduce here to $(\mathbb{E}[g])^2 \le \mathbb{E}[g^2] \le \mathbb{E}[g]$. Across the Nishimori transition at $p_c \simeq 0.109$~\cite{lessa2025strong,hasenbusch2008multicritical,wan2025revisiting}, this conditional uncertainty directly governs the attainable metrological precision. For $p < p_c$, the surrounding record determines $x_i$ with vanishing error as $R \to \infty$; subsystem measurements on $A$ then recover the full global sensitivity, $F_Q(\sigma_A, Z_i) \to 4$, and $\ell_{Q,A}(Z_i) \to 0$. For $p > p_c$, by contrast, a finite uncertainty in $x_i$ survives as $R \to \infty$: because the two eigenstates $x_i = \pm 1$ respond to the rotation $e^{-i\theta Z_i}$ with opposite signs, this residual uncertainty partially cancels the phase signal and leaves a nonzero QFI loss, diagnosing local SWSSB. For Fig.~\ref{M-fig:examples}(c) of the main text, we obtain $\ell_{Q,A}(Z_i)$ and $f_A(Z_i)$ by averaging $g^2$ and $g$ over $10^4$ independent bond-error configurations on the bonds incident on $A$ for each $p$ and square window of side $2R$.  %For each sample, $g=\mathrm{sech}(\Delta_i/2)$, where $\Delta_i=\ln[P_A(\bm{x}^{(i)})/P_A(\bm{x})]$ and $\bm{x}^{(i)}$ denotes $\bm{x}$ with $x_i$ flipped. We evaluate this probability ratio using Gaussian transfer matrices for the dual random-bond Ising model with free boundaries, inserting a defect line from $i$ to the boundary.

%----------------------------------------
\iffalse
Finally, to express both quantities directly in terms of the configuration probabilities $P_A(\bm{x})$ in a form convenient for sampling, we rewrite Eqs.~\eqref{eq:S_ising_var} and~\eqref{eq:S_ising_fA} using the log-likelihood ratio for reversing $x_i$,
\begin{equation}
  \Delta_i(\bm{x}) = \ln\frac{P_A(\bm{x}^{(i)})}{P_A(\bm{x})},
  \label{eq:S_ising_Delta}
\end{equation}
where $\bm{x}^{(i)}$ denotes $\bm{x}$ with $x_i$ flipped to $-x_i$. Using $P_A(x_i \mid \bm{x}_{\setminus i}) = (1 + e^{\Delta_i})^{-1}$ and $P_A(-x_i \mid \bm{x}_{\setminus i}) = e^{\Delta_i}(1 + e^{\Delta_i})^{-1}$, we find $m_i = -x_i \tanh(\Delta_i / 2)$ and hence $1 - m_i^2 = \mathrm{sech}^2(\Delta_i / 2)$. Because $\Delta_i(\bm{x}^{(i)}) = -\Delta_i(\bm{x})$ and $\mathrm{sech}$ is even, $\mathrm{sech}(\Delta_i / 2)$ depends only on $\bm{x}_{\setminus i}$, so the average over $\bm{x}_{\setminus i}$ can be written directly as an average over full configurations $\bm{x} \sim P_A$:
\begin{equation}
  \ell_{Q,A}(Z_i) = \mathbb{E}_{\bm{x} \sim P_A}\!\left[\mathrm{sech}^2\!\frac{\Delta_i(\bm{x})}{2}\right], \qquad
  f_A(Z_i) = \mathbb{E}_{\bm{x} \sim P_A}\!\left[\mathrm{sech}\frac{\Delta_i(\bm{x})}{2}\right],
  \label{eq:S_ising_sech}
\end{equation}
where configurations $\bm{x} \sim P_A$ are generated by drawing independent bond errors on the bonds incident on $A$.
\fi

\section{Single-Site QFI Loss and the Two-Point Fidelity Correlator}
\label{sec:single_bound}

In this section, we prove the two-sided bound between the single-site QFI loss and the two-point fidelity correlator stated in the main text,
\begin{equation}
  \max_{\tilde{h}} f_{ij}(h, \tilde{h})^2 \le \ell_{Q,\bar{j}}(h_i) \le d^2 \|h_i\|_\infty \max_{\tilde{h}} f_{ij}(h, \tilde{h}),
  \label{eq:S_single_bound}
\end{equation}
where $j \neq i$ is the erased site with local Hilbert-space dimension $d$, $\sigma_{\bar{j}} = \mathrm{Tr}_j\,\rho$ is the state retained on its complement $\bar{j}$, and the maxima run over Hermitian operators $\tilde{h}$ on site $j$ satisfying $\|\tilde{h}\|_\infty \le 1$.  We consider the general bound $f_A(h_i)^2 \le \ell_{Q,A}(h_i) \le \|h_i\|_\infty f_A(h_i)$ in the main text and choose $A = \bar{j}$; it is then sufficient to show that $\max_{\tilde{h}} f_{ij}(h, \tilde{h}) \le f_{\bar{j}}(h_i) \le d^2 \max_{\tilde{h}} f_{ij}(h, \tilde{h})$, where $f_{\bar{j}}(h_i) = F(\sigma_{\bar{j}}, h_i \sigma_{\bar{j}} h_i)$.

We first prove the lower bound. Applying the data-processing inequality of the fidelity under the partial trace $\mathrm{Tr}_j$~\cite{watrous2018theory}, we have
\begin{equation}
  f_{ij}(h, \tilde{h}) = F\big(\rho,\, h_i \tilde{h}_j \rho\, \tilde{h}_j h_i\big) \le F\big(\sigma_{\bar{j}},\, \mathrm{Tr}_j(h_i \tilde{h}_j \rho\, \tilde{h}_j h_i)\big).
\end{equation}
Writing $\Delta_j = \|\tilde{h}\|_\infty^2 I_j - \tilde{h}_j^2 \ge 0$ on site $j$, cyclicity of $\mathrm{Tr}_j$ gives $\|\tilde{h}\|_\infty^2 \sigma_{\bar{j}} - \mathrm{Tr}_j(\tilde{h}_j \rho\, \tilde{h}_j) = \mathrm{Tr}_j(\sqrt{\Delta_j}\,\rho\sqrt{\Delta_j}) \ge 0$, so conjugating by $h_i$ yields
\begin{equation}
  \mathrm{Tr}_j\big(h_i \tilde{h}_j \rho\, \tilde{h}_j h_i\big) = h_i\, \mathrm{Tr}_j\big(\tilde{h}_j \rho\, \tilde{h}_j\big)\, h_i \le \|\tilde{h}\|_\infty^2\, h_i \sigma_{\bar{j}} h_i.
\end{equation}
Since $0 \le \tau_1 \le \tau_2$ implies $0 \le \sqrt{\sigma_{\bar{j}}}\,\tau_1\sqrt{\sigma_{\bar{j}}} \le \sqrt{\sigma_{\bar{j}}}\,\tau_2\sqrt{\sigma_{\bar{j}}}$ and hence $F(\sigma_{\bar{j}}, \tau_1) \le F(\sigma_{\bar{j}}, \tau_2)$ by the operator monotonicity of the square root, it follows that for every Hermitian $\tilde{h}$ with $\|\tilde{h}\|_\infty \le 1$,
\begin{equation}
  f_{ij}(h, \tilde{h}) \le F\big(\sigma_{\bar{j}},\, \|\tilde{h}\|_\infty^2 h_i \sigma_{\bar{j}} h_i\big) = \|\tilde{h}\|_\infty\, f_{\bar{j}}(h_i) \le f_{\bar{j}}(h_i),
\end{equation}
which gives the lower bound $\max_{\tilde{h}} f_{ij}(h, \tilde{h})^2 \le f_{\bar{j}}(h_i)^2 \le \ell_{Q,\bar{j}}(h_i)$.
%where $f_{\bar{j}}(h_i) = F(\sigma_{\bar{j}}, h_i \sigma_{\bar{j}} h_i)$. Combining this with the general lower bound $f_A(h_i)^2 \le \ell_{Q,A}(h_i)$ from the main text for $A = \bar{j}$ gives $\max_{\tilde{h}} f_{ij}(h, \tilde{h})^2 \le f_{\bar{j}}(h_i)^2 \le \ell_{Q,\bar{j}}(h_i)$.
%Applying the general bound $f_A(h_i)^2 \le \ell_{Q,A}(h_i) \le \|h_i\|_\infty f_A(h_i)$ to $A = \bar{j}$ reduces Eq.~\eqref{eq:S_single_bound} to showing $\max_{\tilde{h}} f_{ij}(h, \tilde{h}) \le f_{\bar{j}}(h_i) \le d^2 \max_{\tilde{h}} f_{ij}(h, \tilde{h})$, where $f_{\bar{j}}(h_i) = F(\sigma_{\bar{j}}, h_i \sigma_{\bar{j}} h_i)$.

We next prove the upper bound $f_{\bar{j}}(h_i) \le d^2 \max_{\tilde{h}} f_{ij}(h, \tilde{h})$. The main difficulty in bounding the local fidelity correlator of the retained state is that the partial trace over the erased site appears inside an operator square root, preventing a direct expansion in terms of local operators on that site. To overcome this obstacle, we factorize the retained state through the square root of the global state and use polar decomposition to rewrite the local fidelity correlator as the trace norm of an auxiliary block operator with identical nonzero singular values. Because each block directly corresponds to a two-point fidelity correlator with a basis operator on the erased site, applying the triangle inequality across all blocks and decomposing each basis operator into Hermitian parts yields the desired upper bound.

Concretely, choosing an orthonormal basis $\{|b\rangle_j\}_{b=1}^d$ of site $j$, we decompose $\sigma_{\bar{j}} = \mathrm{Tr}_j\,\rho$ as %we write the partial trace $\sigma_{\bar{j}} = \mathrm{Tr}_j\,\rho$ in terms of the Kraus operators  as
%We next prove the upper bound. By the general upper bound $\ell_{Q,A}(h_i) \le \|h_i\|_\infty\, f_A(h_i)$ from the main text for $A = \bar{j}$, it suffices to show that $f_{\bar{j}}(h_i) \le d^2 \max_{\tilde{h}} f_{ij}(h, \tilde{h})$. Choosing an orthonormal basis $\{|b\rangle_j\}_{b=1}^d$ of site $j$, we write the partial trace $\sigma_{\bar{j}} = \mathrm{Tr}_j\,\rho$ in the Kraus form
\begin{equation}
  \sigma_{\bar{j}} = \sum_{b=1}^{d} K_b K_b^\dagger, \qquad K_b = \big(I_{\bar{j}} \otimes \langle b|_j\big)\sqrt{\rho},
  \label{eq:S_single_kraus}
\end{equation}
where each $K_b$ maps the full Hilbert space $\mathcal{H}$ to $\mathcal{H}_{\bar{j}}$.
We then define the operator $K = \sum_{b=1}^d \langle b|_{\mathrm{anc}} \otimes K_b : \mathcal{H}_{\mathrm{anc}} \otimes \mathcal{H} \to \mathcal{H}_{\bar{j}}$ with a $d$-dimensional ancilla $\mathcal{H}_{\mathrm{anc}}$ spanned by the orthonormal basis $\{|b\rangle_{\mathrm{anc}}\}_{b=1}^d$, which satisfies $K K^\dagger = \sigma_{\bar{j}}$.
%We then define the operator $K = \sum_{b=1}^d \langle b|_{\mathrm{anc}} \otimes K_b : \mathbb{C}^d \otimes \mathcal{H} \to \mathcal{H}_{\bar{j}}$ with a $d$-dimensional ancilla spanned by the orthonormal basis $\{|b\rangle_{\mathrm{anc}}\}_{b=1}^d$, which satisfies $K K^\dagger = \sigma_{\bar{j}}$. 
By polar decomposition, $K = \sqrt{\sigma_{\bar{j}}}\, U$, where $U$ is a partial isometry onto the support of $\sigma_{\bar{j}}$. % satisfying $U U^\dagger \sqrt{\sigma_{\bar{j}}} = \sqrt{\sigma_{\bar{j}}}$. 
Consequently, $K^\dagger h_i K = U^\dagger (\sqrt{\sigma_{\bar{j}}}\, h_i \sqrt{\sigma_{\bar{j}}}) U$ has the same nonzero singular values as $\sqrt{\sigma_{\bar{j}}}\, h_i \sqrt{\sigma_{\bar{j}}}$, yielding
\begin{equation}
  f_{\bar{j}}(h_i) = \big\|\sqrt{\sigma_{\bar{j}}}\, h_i \sqrt{\sigma_{\bar{j}}}\big\|_1 = \big\|K^\dagger h_i K\big\|_1.
\end{equation}
Because $h_i$ acts on $\mathcal{H}_{\bar{j}}$, one has $(I_{\bar{j}} \otimes |a\rangle_j)\, h_i\, (I_{\bar{j}} \otimes \langle b|_j) = h_i \otimes E_{ab}$ with the matrix units $E_{ab} = |a\rangle\langle b|_j$ on site $j$, so $K_a^\dagger h_i K_b = \sqrt{\rho}\, h_i E_{ab} \sqrt{\rho}$ and $K^\dagger h_i K$ takes the $d \times d$ block form
\begin{equation}
  K^\dagger h_i K = \sum_{a,b=1}^{d} |a\rangle\langle b|_{\mathrm{anc}} \otimes \sqrt{\rho}\, h_i E_{ab} \sqrt{\rho}.
  \label{eq:S_single_block}
\end{equation}
Since $f_{ij}(h, O) \equiv F(\rho, h_i O_j \rho\, O_j^\dagger h_i) = \|\sqrt{\rho}\, h_i O_j \sqrt{\rho}\|_1$ for any operator $O$ on site $j$, each term in Eq.~\eqref{eq:S_single_block} has trace norm $\||a\rangle\langle b|_{\mathrm{anc}} \otimes \sqrt{\rho}\, h_i E_{ab} \sqrt{\rho}\|_1 = f_{ij}(h, E_{ab})$, and the triangle inequality for the trace norm gives
\begin{equation}
  f_{\bar{j}}(h_i) \le \sum_{a,b=1}^{d} f_{ij}(h, E_{ab}).
\end{equation}

Finally, we bound each term by the maximum over Hermitian operators on site $j$: $E_{aa}$ is  Hermitian with $\|E_{aa}\|_\infty = 1$, while for $a \neq b$ we write $E_{ab} = \frac{1}{2}(\tilde{h}_{ab}^+ - i \tilde{h}_{ab}^-)$ with the Hermitian unit-norm operators $\tilde{h}_{ab}^+ = E_{ab} + E_{ba}$ and $\tilde{h}_{ab}^- = i(E_{ab} - E_{ba})$. By the triangle inequality, $f_{ij}(h, E_{ab}) \le \frac{1}{2} f_{ij}(h, \tilde{h}_{ab}^+) + \frac{1}{2} f_{ij}(h, \tilde{h}_{ab}^-) \le \max_{\tilde{h}} f_{ij}(h, \tilde{h})$ for every pair $(a, b)$. Summing over all $d^2$ pairs yields $f_{\bar{j}}(h_i) \le d^2 \max_{\tilde{h}} f_{ij}(h, \tilde{h})$, and hence
\begin{equation}
  \ell_{Q,\bar{j}}(h_i) \le \|h_i\|_\infty\, f_{\bar{j}}(h_i) \le d^2 \|h_i\|_\infty \max_{\tilde{h}} f_{ij}(h, \tilde{h}),
\end{equation}
completing the proof of Eq.~\eqref{eq:S_single_bound}. The block decomposition~\eqref{eq:S_single_block} also shows directly why maximizing over $\tilde{h}$ is required in the upper bound: $f_{\bar{j}}(h_i)$, and thus $\ell_{Q,\bar{j}}(h_i)$, collects correlations of $h_i$ with all $d^2$ operators on site $j$, whereas $f_{ij}(h, \tilde{h})$ for a fixed $\tilde{h}$ probes only one of them.

%for every vector $|v\rangle$ of $\bar{j}$, $\langle v|\mathrm{Tr}_j(\tilde{h}_j \rho\, \tilde{h}_j)|v\rangle = \mathrm{Tr}\big[\rho^{1/2}(|v\rangle\langle v| \otimes \tilde{h}^2)\rho^{1/2}\big] \le \|\tilde{h}\|_\infty^2 \langle v|\sigma_{\bar{j}}|v\rangle$

% =====================================================================
%  Sec. III of the Supplemental Material: examples of single-site QFI loss
%  and global SWSSB (9 Dec 2026). Insert after Sec. II (sec:single_bound),
%  before Sec. "QFI loss as classical fluctuation ..." (sec:physical_meaning).
%  The label sec:single_examples is the one already used in the SM overview.
%  Figure: figS_single.pdf = three-panel single-site counterpart of Fig. 2,
%  (a) Gaussian [single_ab (a)], (b) XXZ eigenstates [single_ab (b), beta_gc],
%  (c) decohered Ising [Fig. S1(b) of 2 Dec, relabelled (c)].
%  New citation keys (entries in supp_single_refs.bib): araki1969gibbs,
%  lessa2025strong, hasenbusch2008multicritical, kac1952combinatorial,
%  cimasoni2010generalized.
% =====================================================================

\section{Examples of Single-Site QFI Loss and Global SWSSB}
\label{sec:single_examples}

In this section, we compute the single-site QFI loss $\ell_{Q,\bar{j}}(h_i)$ for the states and probes of the three examples in Sec.~\ref{sec:local_examples}, showing how it diagnoses global SWSSB. The first two examples, the Gaussian states and the thermal eigenstates, are pure and therefore have no global SWSSB; accordingly, their single-site loss vanishes at large separation. In contrast, the decohered Ising model is a mixed state and exhibits a transition from the strongly symmetric phase to the global SWSSB phase.

%The numerical results are collected in Fig.~\ref{fig:single_examples}, whose three panels are the single-site counterparts of Figs.~\ref{M-fig:examples}(a)--(c) of the main text.

\begin{figure}[b]
  \centering
  \includegraphics[width=\textwidth]{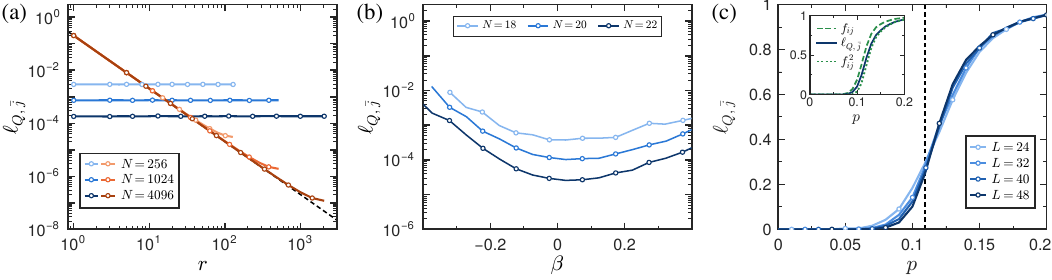}
  \caption{Single-site QFI loss $\ell_{Q,\bar{j}}(h_i)$ in the three examples  of the main text.
(a)~Gaussian fermions at filling $\nu=1/4$ with $h_i=c_i+c_i^\dagger$, versus the separation $r=|i-j|$, for $N=256$, $1024$, and $4096$ (light to dark). Blue: random Gaussian state, averaged over realizations and over all probe sites; it does not depend on $r$ and agrees with Eq.~\eqref{eq:S_single_goe}. Orange: ground state of the tight-binding chain with antiperiodic boundary conditions, shown for odd $r$; the dashed line marks $2/(\pi^2r^2)$, the value of Eq.~\eqref{eq:S_single_fermi} for odd $r$.
(b)~Eigenstates of the $J_1$-$J_2$ XXZ chain~\eqref{eq:S_xxz} with $J_1=1$ and $J_2=\Delta=1/2$ in the $S^z=0$, momentum $k=0$ sector with $h_i=X_i$, at the largest separation $r=N/2$, versus the inverse temperature $\beta$ of the eigenstates, for $N=18$, $20$, and $22$ (light to dark). Solid lines show averages over eigenstates in bins of width $0.05$.
    (c)~Two-dimensional decohered Ising model with $h_i=Z_i$, versus the error probability $p$, on $L\times L$ square lattices with $L=24$, $32$, $40$, and $48$ (light to dark). The sites $i$ and $j$ lie on the central row at columns $L/4$ and $3L/4$, with $r=L/2$. Each point averages $2000$ error configurations. The dashed line marks the Nishimori point $p_c\simeq0.109$. Inset: $f_{ij}(Z,Z)$ (dashed), $\ell_{Q,\bar{j}}(Z_i)$ (solid), and $f_{ij}(Z,Z)^2$ (dotted) for $L=48$, illustrating Eq.~\eqref{eq:S_single_bound}.}
  \label{fig:single_examples}
  \label{fig:single_examples}
\end{figure}

\subsection{Gaussian fermions}
\label{sec:single_gauss}

Setting $B=\{j\}$ in Eq.~\eqref{eq:S_gauss_loss}, we obtain the exact single-site QFI loss of every $\mathrm{U}(1)$ strongly symmetric Gaussian state,
\begin{equation}
  \ell_{Q,\bar{j}}(h_i)=4|C_{ij}|^2=4\big|\langle c_i^\dagger c_j\rangle\big|^2.
  \label{eq:S_single_gauss}
\end{equation}

For the random Gaussian state of Sec.~\ref{sec:gauss_goe}, using the orthogonal Weingarten calculus gives the second moment $\mathbb{E}[C_{ij}^2]=m(N-m)/[N(N-1)(N+2)]$ for $i\neq j$~\cite{collins2006integration}, and hence
\begin{equation}
  \mathbb{E}\big[\ell_{Q,\bar{j}}(h_i)\big]=\frac{4\nu(1-\nu)N}{(N-1)(N+2)},
  \label{eq:S_single_goe}
\end{equation}
which is independent of the distance $|i-j|$ and of order $N^{-1}$. The single-site loss therefore vanishes in the thermodynamic limit for every pair $(i,j)$.

For the ground state of the one-dimensional free Fermi gas, Eq.~\eqref{eq:S_single_gauss} gives
\begin{equation}
  \ell_{Q,\bar{j}}(h_i)=\frac{4\sin^2(k_Fr)}{\pi^2r^2},\qquad r=|i-j|\ge1,
  \label{eq:S_single_fermi}
\end{equation}
which decays as $r^{-2}$.  Figure~\ref{fig:single_examples}(a) shows the numerical results for both Gaussian states, which agree well with these analytical predictions.

\subsection{Thermal eigenstates}
\label{sec:single_thermal}

We consider the eigenstates of the $J_1$-$J_2$ XXZ chain~\eqref{eq:S_xxz} introduced in Sec.~\ref{sec:thermal_xxz}, with the same parameters ($J_1=1$, $J_2=\Delta=1/2$, periodic boundary conditions) and probe $h_i=X_i$. We numerically compute the single-site QFI loss $\ell_{Q,\bar{j}}(X_i)$ for all eigenstates in the $S^z=0$, zero-momentum ($k=0$) sector at the largest separation, $r=N/2$, for $N=18$, $20$, and $22$; Fig.~\ref{fig:single_examples}(b) shows the bin-averaged loss as a function of the inverse temperature $\beta$ of each eigenstate.  Although these eigenstates satisfy ETH and have a nonzero exterior loss, their single-site loss decreases with increasing $N$. It therefore vanishes in the thermodynamic limit, showing that thermal eigenstates exhibit local SWSSB but no global SWSSB.

\subsection{Two-dimensional decohered Ising model}
\label{sec:single_ising}

For the decohered Ising state $\rho_p$ of Sec.~\ref{sec:ising} with the probe $h_i=Z_i$, the retained state $\sigma_{\bar{j}}$ remains diagonal in the $X$ basis, and the conditional-variance form~\eqref{eq:S_ising_var} still holds with $A=\bar{j}$. Let $P(\bm{x})$ be the probability of the $X$-basis configuration $\bm{x}$ in $\rho_p$. The strong symmetry imposes $\prod_kx_k=1$, so the configuration $\bm{x}_{\bar{j}\setminus i}$ of the other retained sites fixes $x_ix_j$. Conditioning on it therefore leaves exactly two configurations of the full lattice, $\bm{x}$ and $\bm{x}^{(ij)}$, where the latter has both $x_i$ and $x_j$ reversed, and the conditional variance of $x_i$ becomes
\begin{equation}
  \mathrm{Var}(x_i\mid\bm{x}_{\bar{j}\setminus i})=\frac{4P(\bm{x})P(\bm{x}^{(ij)})}{\big[P(\bm{x})+P(\bm{x}^{(ij)})\big]^2}=\mathrm{sech}^2\frac{\Delta_{ij}(\bm{x})}{2},\qquad
  \Delta_{ij}(\bm{x})=\ln\frac{P(\bm{x}^{(ij)})}{P(\bm{x})}.
  \label{eq:S_single_ising_var}
\end{equation}
This depends only on the pair $\{\bm{x},\bm{x}^{(ij)}\}$, whose total weight $P(\bm{x})+P(\bm{x}^{(ij)})$ is the marginal probability of $\bm{x}_{\bar{j}\setminus i}$, so the average in Eq.~\eqref{eq:S_ising_var} can be taken over full configurations,
\begin{equation}
  \ell_{Q,\bar{j}}(Z_i)=\mathbb{E}_{\bm{x}\sim P}\Big[\mathrm{sech}^2\frac{\Delta_{ij}(\bm{x})}{2}\Big].
  \label{eq:S_single_ising}
\end{equation}
The ratio $e^{\Delta_{ij}}$ is a disorder-operator correlator of the random-bond Ising model on the Nishimori line~\cite{lessa2025strong}. Numerically, we evaluate $\Delta_{ij}$ exactly for each sampled error configuration using the Kac--Ward determinant~\cite{kac1952combinatorial}, and average Eq.~\eqref{eq:S_single_ising} over the samples. The resulting single-site loss, shown in Fig.~\ref{fig:single_examples}(c), exhibits a transition from the strongly symmetric phase to the global SWSSB phase, with the transition point close to the Nishimori point $p_c\simeq0.109$~\cite{hasenbusch2008multicritical,wan2025revisiting}.

\section{QFI loss as classical fluctuation and recovery of the global QFI}
\label{sec:physical_meaning}

In this section, we provide a physical interpretation of the QFI loss $\ell_{Q,A}(h_i)$ in terms of classical fluctuations. We first show that, for any compact on-site symmetry group $G$, erasing $B$ converts quantum fluctuations of the charged probe $h_i$ into classical fluctuations across pure-state decompositions of $\sigma_A = \mathrm{Tr}_B\,\rho$. We then show that, for Abelian symmetry $G$, measuring the symmetry charge of the erased region $B$ and conditioning the readout of $A$ on this single classical outcome removes these classical fluctuations and recovers the global QFI.

\subsection{Classical fluctuation of the probe created by erasure}
\label{sec:classical_fluct}

For a quantum state $\tau$, consider a pure-state decomposition $\tau = \sum_z p_z |\psi_z\rangle\langle\psi_z|$ with probabilities $p_z > 0$ and normalized pure states $|\psi_z\rangle$. The variance $\mathrm{Var}_\tau(h) = \mathrm{Tr}(\tau h^2) - \langle h \rangle_\tau^2$ of a Hermitian operator $h$, with $\langle h \rangle_\tau = \mathrm{Tr}(\tau h)$, decomposes into the average quantum variance within each pure state and the classical variance of the expectation values across the ensemble,
\begin{equation}
  \mathrm{Var}_\tau(h) = \sum_z p_z\,\mathrm{Var}_{\psi_z}(h) + \sum_z p_z\big(\langle\psi_z | h | \psi_z\rangle - \langle h \rangle_\tau\big)^2,
  \label{eq:S_var_split}
\end{equation}
where $\mathrm{Var}_{\psi_z}(h) = \langle\psi_z | h^2 | \psi_z\rangle - \langle\psi_z | h | \psi_z\rangle^2$. A mixed state $\tau$ admits infinitely many pure-state decompositions, and the two terms in Eq.~\eqref{eq:S_var_split} depend on the choice of decomposition. Nevertheless, by the convex-roof theorem for the QFI~\cite{toth2013extremal,yu2013quantum}, the minimum average quantum variance over all pure-state decompositions depends only on $\tau$ and $h$,
\begin{equation}
   \min_{\{p_z, |\psi_z\rangle\}} \sum_z p_z\,\mathrm{Var}_{\psi_z}(h) =  \frac{1}{4} F_Q(\tau, h).
  \label{eq:S_convex_roof}
\end{equation}
Subtracting Eq.~\eqref{eq:S_convex_roof} from Eq.~\eqref{eq:S_var_split} shows that the complementary quantity
\begin{equation}
  \mathcal{C}(\tau, h) \equiv \mathrm{Var}_\tau(h) - \frac{1}{4} F_Q(\tau, h) = \max_{\{p_z, |\psi_z\rangle\}} \sum_z p_z\big(\langle\psi_z | h | \psi_z\rangle - \langle h \rangle_\tau\big)^2 \ge 0
  \label{eq:S_classical_fluct}
\end{equation}
quantifies the maximal classical fluctuation of $h$ in $\tau$. It is the largest part of $\mathrm{Var}_\tau(h)$ that can be attributed to classical mixing of pure states with different expectation values of $h$. 

We now apply this to the QFI loss of an arbitrary state $\rho$. Since $h_i$ acts within $A$, erasing $B$ leaves its first two moments unchanged, so $\mathrm{Var}_{\sigma_A}(h_i) = \mathrm{Var}_\rho(h_i)$. The QFI loss can then be written as
\begin{equation}
  \ell_{Q,A}(h_i) = \mathcal{C}(\sigma_A, h_i) - \mathcal{C}(\rho, h_i).
  \label{eq:S_classical_diff}
\end{equation}
At fixed total variance $\mathrm{Var}_\rho(h_i)$, erasing $B$ thus converts an amount $\ell_{Q,A}(h_i)$ of metrologically useful quantum fluctuation of $h_i$ into classical fluctuation.

We now consider a strongly symmetric state $\rho$. As shown in the main text, the charged probe then has zero mean,  and its QFI equals four times its variance, $F_Q(\rho, h_i) = 4\,\mathrm{Var}_\rho(h_i) = 4\,\mathrm{Tr}(\rho h_i^2)$. Consequently, $\mathcal{C}(\rho, h_i) = 0$: the fluctuation of a charged probe in a strongly symmetric state is purely quantum. Since also $\langle h_i \rangle_{\sigma_A} = \langle h_i \rangle_\rho = 0$, Eq.~\eqref{eq:S_classical_diff} simplifies to
\begin{equation}
  \ell_{Q,A}(h_i) = \mathcal{C}(\sigma_A, h_i) = \max_{\{p_z, |\psi_z\rangle\}} \sum_z p_z \langle\psi_z | h_i | \psi_z\rangle^2,
  \label{eq:S_loss_roof}
\end{equation}
where the maximum runs over all pure-state decompositions $\sigma_A = \sum_z p_z |\psi_z\rangle\langle\psi_z|$.

Equation~\eqref{eq:S_loss_roof} is the convex-roof interpretation stated in the main text: the QFI loss is the largest classical fluctuation of $h_i$ over pure-state decompositions of $\sigma_A$. Although $\sigma_A$ is still weakly symmetric under $U_g^A = \bigotimes_{x \in A} u_x(g)$, so that $\langle h_i \rangle_{\sigma_A} = 0$, it can be decomposed into symmetry-breaking pure states with $\langle\psi_z | h_i | \psi_z\rangle \neq 0$. By contrast, every pure-state decomposition of $\rho$ consists of symmetric states. The QFI loss vanishes if and only if no pure state in the support of $\sigma_A$ is polarized, i.e., $\Pi_A h_i \Pi_A = 0$, with $\Pi_A$ the projector onto the support of $\sigma_A$.  Local SWSSB therefore means that $\sigma_A$ admits polarized decompositions whose mean-square polarization survives as $R \to \infty$. Similarly, global SWSSB means that erasing a single distant site $j$ already allows polarized decompositions of $\sigma_{\bar j}$, whose mean-square polarization at site $i$ survives as $|i-j| \to \infty$.

%From a purification perspective, let $|\Psi\rangle$ purify $\rho$ with an ancillary environment $E$, so that $\rho = \mathrm{Tr}_E |\Psi\rangle\langle\Psi|$ and $\sigma_A = \mathrm{Tr}_{BE} |\Psi\rangle\langle\Psi|$. By the Hughston--Jozsa--Wootters theorem~\cite{hughston1993complete}, every pure-state decomposition of $\rho$ can be prepared by a generalized measurement on $E$ alone, whereas every pure-state decomposition of $\sigma_A$ can be prepared by a generalized measurement on $BE$. Because $\mathcal{C}(\rho, h_i) = 0$, measurements restricted to $E$ prepare only unpolarized states at site $i$, whereas Eq.~\eqref{eq:S_loss_roof} implies that joint measurements accessing the erased region $B$ can steer $A$ into symmetry-broken branches $|\psi_z\rangle$ with mean-square polarization $\ell_{Q,A}(h_i)$, reflecting the correlations between $A$ and $B$ lost under erasure.

\subsection{Restoring the global QFI via the charge of the erased region}
\label{sec:charge_restoration}

For an Abelian symmetry group $G$, the classical fluctuation $\mathcal{C}(\sigma_A, h_i)$ originates from a single classical variable: the symmetry charge of the erased region $B$. Write $U_g = U_g^A \otimes U_g^B$. Since $G$ is Abelian, its irreducible representations are one-dimensional characters $\chi_q(g)$, and we let $\Pi_q^B$ project onto the sector of $B$ with charge $q$, $U_g^B \Pi_q^B = \chi_q(g)\Pi_q^B$. Measuring the charge of $B$ yields outcome $q$ with Born probability
$p_q = \mathrm{Tr}(\Pi_q^B \rho)$, leaving $A$ in the conditional state
\begin{equation}
  \sigma_{A,q} = \frac{1}{p_q}\,\mathrm{Tr}_B\big(\Pi_q^B \rho\, \Pi_q^B\big), \qquad \sigma_A = \sum_q p_q\, \sigma_{A,q},
  \label{eq:S_cond_states}
\end{equation}
where the sums run over outcomes with $p_q > 0$. Because $\Pi_q^B$ commutes with $U_g$, the strong symmetry $U_g \rho = e^{i\phi_g}\rho$ gives $U_g^A\, \Pi_q^B \rho\, \Pi_q^B = e^{i\phi_g}\chi_q(g)^*\, \Pi_q^B \rho\, \Pi_q^B$. Tracing out $B$, we obtain
\begin{equation}
  U_g^A \sigma_{A,q} = e^{i\phi_g}\chi_q(g)^*\, \sigma_{A,q}.
  \label{eq:S_cond_strong}
\end{equation}
Each conditional state is therefore strongly symmetric on $A$, with the charge of $A$ fixed by global charge conservation. Since the condition $\mathcal{T}_G(h_i) = 0$ involves only site $i$, Eq.~\eqref{M-eq:baseline} of the main text applies to $\sigma_{A,q}$ on $A$ and gives $F_Q(\sigma_{A,q}, h_i) = 4\,\mathrm{Tr}(\sigma_{A,q} h_i^2)$. Averaging over $q$, we obtain
\begin{equation}
  \sum_q p_q F_Q(\sigma_{A,q}, h_i) = 4\,\mathrm{Tr}(\sigma_A h_i^2) = F_Q(\rho, h_i).
  \label{eq:S_charge_sum}
\end{equation}
Since the encoding $e^{-i\theta h_i}$ acts within $A$, it commutes with $\Pi_q^B$, so $p_q$ does not depend on $\theta$. 
A protocol that first measures the charge of $B$ and then performs on $A$ the optimal measurement for $\sigma_{A,q}$ therefore attains the classical Fisher information $\sum_q p_q F_Q(\sigma_{A,q}, h_i)$, which by Eq.~\eqref{eq:S_charge_sum} equals the global QFI. It thus asymptotically saturates the quantum Cram\'er--Rao bound set by the global QFI, which is the best precision achievable by any measurement on the global system. Inserting Eq.~\eqref{eq:S_charge_sum} into the definition of the QFI loss turns it into the convexity gap of the QFI over the conditional states,
\begin{equation}
  \ell_{Q,A}(h_i) = \frac{1}{4}\Big[\sum_q p_q F_Q(\sigma_{A,q}, h_i) - F_Q(\sigma_A, h_i)\Big].
  \label{eq:S_convexity_gap}
\end{equation}

In terms of Sec.~\ref{sec:classical_fluct}, each $\sigma_{A,q}$ is strongly symmetric on $A$, so $\mathcal{C}(\sigma_{A,q}, h_i) = 0$. Within a sector of fixed charge, the fluctuation of $h_i$ is purely quantum, and the classical fluctuation $\mathcal{C}(\sigma_A, h_i) = \ell_{Q,A}(h_i)$ arises entirely from mixing the charge sectors of $A$. Physically, $h_i$ changes the charge of $A$. If the charge of $B$ is known, this change is fully visible; if it is discarded, the change cannot be distinguished from charge that has fluctuated between $A$ and $B$. Local SWSSB therefore means that, however large the subsystem $A$ is, part of the charge change produced by $h_i$ remains masked by charge fluctuations across the boundary of $A$ unless the charge of the exterior is known. Global SWSSB means that charge fluctuations with a single distant site $j$ already mask part of it.  For a non-Abelian symmetry, the sectors of $B$ are labeled by irreducible representations whose dimensions can exceed one, the conditional states are in general only weakly symmetric on $A$, and Eq.~\eqref{eq:S_charge_sum} does not follow from this argument.

\bibliography{biblio}